\documentclass[11pt,letterpaper]{article}
\usepackage[T1]{fontenc}
\usepackage{lmodern}
\usepackage[margin=1in]{geometry}

\usepackage{xcolor}
\usepackage[authoryear,round]{natbib}
\usepackage{algorithm,algorithmic}
\usepackage{microtype}
\usepackage{graphicx}
\usepackage{booktabs,array,multirow}
\usepackage{amsmath,amssymb,amsthm,mathtools}
\usepackage{enumitem}
\usepackage{tikz}
\usetikzlibrary{positioning,fit,calc,arrows.meta,shapes.geometric}
\usepackage[hyperfootnotes=false]{hyperref}

\definecolor{tikzslate}{HTML}{334155}
\usepackage[capitalize,noabbrev]{cleveref}
\definecolor{links}{HTML}{1D3557}
\hypersetup{colorlinks=true,allcolors=links,
  pdftitle={Dimension-Dependent Best-Iterate Convergence of Optimistic Multiplicative Weights},
  pdfauthor={Zhen Zou}}

\setlist[itemize]{leftmargin=1.25em,itemsep=1.5pt,topsep=2pt}
\setlist[enumerate]{leftmargin=1.45em,itemsep=1.5pt,topsep=2pt}

\theoremstyle{plain}
\newtheorem{theorem}{Theorem}
\newtheorem{proposition}{Proposition}
\newtheorem{lemma}{Lemma}[section]

\theoremstyle{definition}
\newtheorem{definition}{Definition}
\newtheorem{remark}{Remark}

\newcommand{\R}{\mathbb{R}}
\newcommand{\DeltaSimp}{\Delta}
\newcommand{\KL}{D_{\mathrm{KL}}}
\newcommand{\DBer}{D_{\mathrm{Ber}}}
\newcommand{\Ent}{\mathcal{H}}
\newcommand{\Soft}{\mathcal{S}}
\newcommand{\LSE}{\mathcal{L}}
\newcommand{\eps}{\varepsilon}
\newcommand{\Otilde}{\widetilde{O}}

\newcommand{\ones}{\mathbf{1}}
\newcommand{\bx}{\mathbf{x}}
\newcommand{\bX}{\mathbf{X}}
\newcommand{\norm}[1]{\left\|#1\right\|}

\title{\textbf{Dimension-Dependent Best-Iterate Convergence\\of Optimistic Multiplicative Weights}}
\author{Zhen Zou}
\date{}
\begin{document}
\maketitle
\vspace{-1.8em}
\begin{abstract}
We study how the number of actions affects the smallest duality gap attained in $T$ rounds of Optimistic Multiplicative Weights Update (OMWU) in two-player zero-sum matrix games. From repeated uniform initialization with a sufficiently small fixed step size, OMWU achieves a polynomial best-iterate rate uniformly over all games of any fixed dimensions, including games with boundary or nonunique equilibria. In $3\times 3$ games with a unique interior equilibrium, our $\Omega_\eta((T\log T)^{-1/3})$ lower bound refutes the conjectured $\Otilde(T^{-1/2})$ rate. Conversely, for $0<\eta\le 1/4$ we prove an $O_\eta(T^{-1/28})$ upper bound for all $3\times 3$ games, including singular matrices and boundary equilibria. The resulting exponents satisfy $1/28\le p_3^{\mathrm{all}}\le p_3^{\mathrm{int}}\le 1/3$ for $0<\eta\le 1/320$. Each additional seven-action block halves the exponent in our lower bound, ruling out a dimension-independent positive exponent even for games with a unique fully mixed equilibrium. For every fixed $d\ge 2$, the worst-case expected gap of a uniformly random iterate remains $\Theta_d(1)$.
\end{abstract}

\section{Introduction}\label{sec:intro}

Optimistic Multiplicative Weights Update (OMWU) is a canonical entropic no-regret method for two-player zero-sum matrix games $\min_{p\in\DeltaSimp_m}\max_{q\in\DeltaSimp_n} p^\top A q$. While its time-averaged iterate $(\bar p_T,\bar q_T)$ attains an $O(1/T)$ duality-gap rate matching Euclidean Optimistic Gradient Descent-Ascent (OGDA), practical applications such as self-play and adversarial training typically deploy a single iterate rather than a mixture over past policies.

\begin{figure}[t]
\centering
\begin{minipage}[t]{0.49\textwidth}
  \vspace{0pt}
  \centering
  {\sffamily\bfseries\footnotesize (a) Dimensional Collapse of Uniform Exponent $p_d^{\mathrm{int}}$}\\[4pt]
  \includegraphics[width=\textwidth]{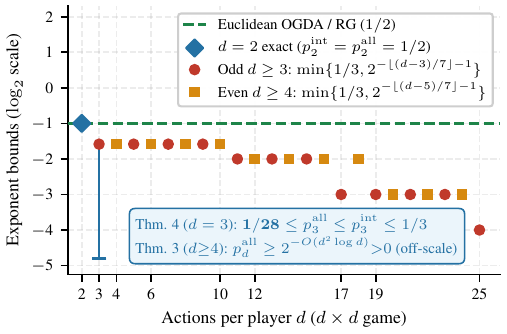}
\end{minipage}\hfill
\begin{minipage}[t]{0.49\textwidth}
  \vspace{0pt}
  \centering
  {\sffamily\bfseries\footnotesize (b) Multi-Block Log-Pit Relay Mechanism ($\delta_{j+1} = A_0\delta_j^2$)}\\[4pt]
  \begin{tikzpicture}[
    font=\sffamily\fontsize{6.6}{7.9}\selectfont,
    pill/.style={rectangle, rounded corners=2.5pt, draw=#1!65!black, fill=#1!10,
                 text width=7.15cm, align=flush center, inner xsep=5pt, inner ysep=3.2pt, line width=0.55pt},
    stage/.style={rectangle, rounded corners=2.5pt, draw=#1!70!black, fill=#1!8,
                  text width=7.15cm, align=flush left, inner xsep=5pt, inner ysep=3.2pt, line width=0.65pt},
    arr/.style={-{Stealth[length=4.4pt,width=3.6pt]}, line width=0.7pt, draw=tikzslate},
    albl/.style={right=4pt, font=\sffamily\fontsize{6.7}{7.9}\selectfont, text=tikzslate}
  ]
    \node[pill=gray] (clock) {%
      \textbf{Global OMWU:} shared softmax normalizer $Z_t$\\
      and scaled clock \mbox{$\tau_t = (t-1)\eta/d$}%
    };
    \node[stage=blue, below=0.22cm of clock] (s0) {%
      \textbf{Stage 0 ($3\times 3$ starter $\delta_0 B$):} active on \mbox{$\tau_t\in[0,\alpha/\delta_0^2]$};\\
      sustains duality gap \mbox{$\ge \Omega(\delta_0/d)$}.%
    };
    \node[stage=orange, below=0.38cm of s0] (s1) {%
      \textbf{Stage 1 ($7\times 7$ relay $D(\delta_1)$):} suppressor $H_1$ drives observers $O_1$\\
      into log-pit \mbox{$-\Omega(1/\delta_1)$}; core $C_1$ keeps KL energy on \mbox{$[D_0/\delta_1,\alpha/\delta_1^2]$}.%
    };
    \node[stage=red, below=0.38cm of s1] (sk) {%
      \textbf{Stage $k$ ($7\times 7$ relay $D(\delta_k)$):} active on \mbox{$[D_0/\delta_k, S]$}\\
      \mbox{$\Rightarrow \min_{1\le t\le T} G_t \ge \tfrac{c_*}{d}\,S^{-2^{-(k+1)}}$}.%
    };
    \node[pill=violet, below=0.22cm of sk] (coup) {%
      \textbf{Odd-cycle coupling} \mbox{$\beta WKW^\top$} \mbox{($\beta = 1/(dT^2)$)}\\
      $\Rightarrow$ unique fully mixed Nash equilibrium%
    };
    \draw[arr] (clock.south) -- (s0.north);
    \draw[arr] (s0.south) -- node[midway, right=2.5pt, font=\sffamily\fontsize{6.7}{7.9}\selectfont, text=tikzslate] {\mbox{$\delta_1 = A_0\delta_0^2$} (squares horizon)} (s1.north);
    \draw[arr, densely dashed] (s1.south) -- node[midway, right=2pt, font=\sffamily\fontsize{6.7}{7.9}\selectfont, text=tikzslate] {\mbox{$\delta_j = A_0\delta_{j-1}^2$} (\mbox{$p_d^{\mathrm{int}} \le 2^{-(k+1)}$})} (sk.north);
    \draw[arr] (sk.south) -- (coup.north);
  \end{tikzpicture}
\end{minipage}
\vspace{2pt}
\caption{\textbf{Dimensional phase transition of OMWU best-iterate convergence.} \textbf{(a)} Upper bounds on $\log_2 p_d^{\mathrm{int}}$ and hence $\log_2 p_d^{\mathrm{all}}$. The diamond is exact (\Cref{lem:p2-lower}). Circles denote odd $d\ge3$ and squares even $d\ge4$ (\Cref{thm:blocks,lem:lift-three}). Dashes mark the Euclidean exponent $1/2$. At $d=3$, the vertical bar marks the proven bracket $1/28\le p_3^{\mathrm{all}}\le p_3^{\mathrm{int}}\le 1/3$ (\Cref{thm:three,thm:three-upper}); the inset also notes the off-scale general-$d$ lower bound (\Cref{thm:upper}). \textbf{(b)} Multi-block relay (\Cref{sec:blocks}, Appendix~\ref{app:blocks}) tiling $[0,S]$ via $\delta_{j+1}=A_0\delta_j^2$.}
\label{fig:hero}
\vspace{-4pt}
\end{figure}

Non-ergodic convergence of OMWU has therefore been studied intensively. \citet{daskalakis2019last} proved asymptotic last-iterate convergence under unique interior Nash equilibria (for sufficiently small, possibly game-dependent step sizes), and \citet{wei2021linear} established instance-dependent linear rates whose constants depend on minimum equilibrium support probabilities and game-dependent error-bound constants. Once instance dependence is removed, however, the behavior changes qualitatively: \citet{cai2024fast} showed that unforgetful OFTRL methods, including OMWU, admit no uniform last-iterate rate, suffering an $\Omega(1)$ duality gap even in $2\times 2$ games after arbitrarily many rounds.

Can OMWU match the uniform $O(T^{-1/2})$ rate of Euclidean OGDA if we select the iterate with the smallest duality gap? \citet{cai2026separation} proved an $O(T^{-1/6})$ best-iterate bound for $2\times 2$ games with a fully mixed equilibrium and an $\Omega(1/\log T)$ random-iterate lower bound (see the preprint, \citealp[Theorems~3 and~1, respectively]{cai2025separation}). For $A\in[-1,1]^{m\times n}$, their loss matrix $B=(A+\ones_m\ones_n^\top)/2$ has entries in $[0,1]$. Running OMWU on $B$ at step size $2\eta$ gives the same iterates as on $A$ at $\eta$, since constant shifts cancel in normalization. As $G_A=2G_B$, their best-iterate bound for $2\eta\le 1/10$ applies here for $\eta\le 1/20$. \citet{lazarsfeld2026when} introduced a dual energy-dissipation analysis, proved $\Omega(1)$ uniform best-iterate lower bounds in KL and total-variation distance, tightened the $2\times 2$ interior-equilibrium duality-gap bound to $O(\sqrt{\log T / T})$, and conjectured (Section~5 and Appendix Remark~L.2):
\begin{quote}\vspace{-3pt}
\emph{``We conjecture that OMWU still obtains a $\Otilde(T^{-1/2})$ uniform best-iterate convergence rate in the general-dimension setting[\dots]''}\vspace{-3pt}
\end{quote}
We refute this conjecture already at $d=3$ and characterize the resulting dimensional phase transition (\Cref{tab:separation}, \Cref{fig:hero}).

\begin{table}[t]
\centering
\caption{\textbf{Prior work vs.\ our results: uniform convergence separation between Euclidean optimistic methods and entropic OMWU} on $d\times d$ games $A\in[-1,1]^{d\times d}$ with a unique interior NE, repeated uniform start, and $0<\eta\le 1/2048$ (Assumption~1 of \cite{lazarsfeld2026when}; \Cref{thm:upper,thm:three-upper} and Euclidean OGDA \cite{cai2022finite,gorbunov2022last} / reflected gradient (RG) \cite{cai2023accelerated} with $\eta\norm{A}_2<1/4$ also allow boundary or non-unique equilibria).}
\label{tab:separation}
\vspace{2pt}
\scriptsize
\setlength{\tabcolsep}{4pt}
\renewcommand{\arraystretch}{1.12}
\begin{tabular}{@{}>{\raggedright\arraybackslash}p{0.155\textwidth}>{\raggedright\arraybackslash}p{0.155\textwidth}>{\raggedright\arraybackslash}p{0.195\textwidth}>{\raggedright\arraybackslash}p{0.435\textwidth}@{}}
\toprule
\textbf{Criterion} & \textbf{Euclidean OGDA / RG} & \textbf{OMWU ($d=2$)} & \textbf{OMWU ($d\ge 3$) \& Structural Bounds (Ours)} \\
\midrule
Average $G(\bar p_T,\bar q_T)$ & $O(1/T)$ & $O(1/T)$ & $O(1/T)$ (all $m\times n$, \Cref{lem:energy}) \\
Last $G(p_T,q_T)$ & $O(T^{-1/2})$ \cite{cai2022finite,gorbunov2022last,cai2023accelerated} & $\Omega(1)$ (\textbf{Prop.~\ref{prop:random}}; cf.\ \cite{cai2024fast}) & $\Omega_d(1)$ (\textbf{\Cref{lem:random-high-d}}; cf.\ \cite{cai2024fast}) \\
\textbf{Best} $\min_{t\le T} G(p_t,q_t)$ & $\mathbf{O(T^{-1/2})}$ (all $d$) & $\Otilde(T^{-1/2})$ \cite{lazarsfeld2026when}; exact $p_2^{\mathrm{int}}=p_2^{\mathrm{all}}=\tfrac{1}{2}$ (\textbf{\Cref{lem:p2-lower}}) & $1/28\le p_3^{\mathrm{all}}\le p_3^{\mathrm{int}}\le 1/3$ (Thms.~\ref{thm:three}, \ref{thm:three-upper}) from $\Omega_\eta((T\log T)^{-1/3})$ for $\eta\le 1/320$ and $O_\eta(T^{-1/28})$ for $\eta\le 1/4$. In general, $2^{-O(d^2\log d)}\le p_d^{\mathrm{all}}\le p_d^{\mathrm{int}}\le 2^{-\Omega(d)}$ (Thms.~\ref{thm:blocks}, \ref{thm:upper}, \Cref{lem:lift-three}). \\
Random $\frac{1}{T}\sum_{t=1}^T G_t$ & $O(T^{-1/2})$ & $\mathbf{\Theta(1)}$ ($\ge 0.002$, $\eta\le 1/2$, \textbf{Prop.~\ref{prop:random}}; prior $\Omega(1/\log T)$) & $\mathbf{\Theta_d(1)}$ ($\ge 0.002/(2d)$, both initializations, \textbf{\Cref{lem:random-high-d}}) \\
Clean-scale prefix & N/A & N/A & $\Omega(D^2)$ failures of Cond.~1 of \Cref{def:clean-scale} on $R_{j+1}=R_j^{20}$ from preset $R_0\ge 64rC_0$ ($D=4r+2$, \textbf{Prop.~\ref{prop:barrier}}) \\
\bottomrule
\end{tabular}
\vspace{-6pt}
\end{table}

\subsection{Model, Quantifier Conventions, and Main Envelope}

Following \citet{lazarsfeld2026when}, the row player minimizes and the column player maximizes $p^\top A q$ over $W = \DeltaSimp_m \times \DeltaSimp_n$, with $A\in[-1,1]^{m\times n}$ and duality gap
\begin{equation}\label{eq:gap-def}
  G(p,q) \;=\; \max_{j\in[n]} (A^\top p)_j \;-\; \min_{i\in[m]} (Aq)_i.
\end{equation}
Both players start from repeated uniform strategies $p_{-1}=p_0=\frac{1}{m}\ones_m$, $q_{-1}=q_0=\frac{1}{n}\ones_n$, and update for $t\ge 0$ via
\begin{equation}\label{eq:omwu}
\begin{aligned}
  p_{t+1} &\propto p_t\odot e^{-\eta A(2q_t-q_{t-1})},\\
  q_{t+1} &\propto q_t\odot e^{\eta A^\top(2p_t-p_{t-1})}.
\end{aligned}
\end{equation}
Assumption~1 of \citet{lazarsfeld2026when} imposes a constant step size $0 < \eta \le \big(216\norm{A}_2 + 36\big)^{-1}$. Since rectangular matrices ($m\neq n$) cannot admit a unique fully mixed Nash equilibrium, we separate the all-matrix and unique-interior worst-case best-iterate quantities:
\begin{equation}\label{eq:B-def}
\begin{aligned}
  B^{\mathrm{all}}_{m,n}(T;\eta) &= \sup_{A \in [-1,1]^{m\times n}} \min_{1\le t\le T} G(p_t,q_t),\\
  B^{\mathrm{int}}_{d,d}(T;\eta) &= \sup_{A \in \mathcal{A}^{\mathrm{int}}_{d,\eta}} \min_{1\le t\le T} G(p_t,q_t),
\end{aligned}
\end{equation}
where $\mathcal{A}^{\mathrm{int}}_{d,\eta} \subseteq [-1,1]^{d\times d}$ denotes square games with a unique fully mixed Nash equilibrium satisfying Assumption~1 for $\eta$. Clearly $B^{\mathrm{int}}_{d,d}(T;\eta) \le B^{\mathrm{all}}_{d,d}(T;\eta)$. Uniformity allows constants to depend on $(m,n,\eta)$ but not on instance-specific equilibrium probabilities; for each horizon $T$, the witness matrix $A_T$ is fixed throughout $1\le t\le T$ and may vary with $T$.

For fixed $0<\eta\le 1/320$ and $\star\in\{\mathrm{all},\mathrm{int}\}$, define $p_d^\star:=\sup\{p>0:B^\star_{d,d}(T;\eta)=O_{d,\eta}(T^{-p})\}$. For $0<\eta\le 1/2048$, \Cref{thm:three,thm:blocks,thm:upper,lem:p2-lower,lem:lift-three} give
\begin{equation}\label{eq:phase}
  2^{-O(d^2 \log d)} \le p_d^{\mathrm{all}} \le p_d^{\mathrm{int}} \le 2^{-\Omega(d)},
\end{equation}
with $p_2^{\mathrm{all}}=p_2^{\mathrm{int}}=1/2$ and $p_d^{\mathrm{int}}\le 1/3$ for $d\ge3$. Every fixed dimension admits a positive exponent, but none works across all dimensions. The general lower bound $p_d^{\mathrm{all}}\ge 2^{-O(d^2\log d)}$ of Thm.~\ref{thm:upper} specializes to $20^{-2066}$ at $d=3$. Thm.~\ref{thm:three-upper} raises this to $1/28$ for all three-action games. Combining it with the unique-interior examples of \Cref{thm:three} gives
\[
  1/28\le p_3^{\mathrm{all}}\le p_3^{\mathrm{int}}\le 1/3
  \qquad (0<\eta\le 1/320).
\]

\subsection{Mechanism Overview, Related Work, and Initializations}

Because OMWU accumulates payoffs in log-probability space, an action suffering early losses is pushed to a deeply negative log-weight ($\log(x_3/x_2)\approx -\Omega(1/\delta)$); once the opponent shifts so that this action becomes profitable by $\Theta(\eps)$, recovering its probability takes $\Omega(1/(\eta\eps\delta))$ steps. In $2\times 2$ games this cannot defeat the best iterate: when the opponent crosses its equilibrium weight $\eps$, both row mass $x$ and equilibrium weight $\delta$ are tiny, leaving no extra degree of freedom. Adding a third action removes this bottleneck: actions~1 and~2 have relative payoffs scaled by $\eps$ while their binary KL energy $H_t$ stays strictly bounded away from zero throughout the crossing window. Setting $\delta\asymp \eps^2\log(1/\eps)$ aligns the crossing window with the oscillation lifetime, while proving monotonicity of the column log-ratio $w_t$ on $[t_0,T_L]$ bounds the shared-softmax coupling disturbance by $<0.185$.

To push $p_d^{\mathrm{int}}$ down exponentially (\Cref{thm:blocks}), we chain $k$ seven-action relay blocks with $\delta_{j+1}\asymp \delta_j^2$, squaring the horizon and halving the exponent per block (\Cref{fig:hero}(b)). Conversely, to prove a positive fixed-dimension polynomial rate across all matrices (\Cref{thm:upper}), we build a legal moving comparator by projecting cumulative mass rather than single iterates, and show via LP concavity, singular-value minor ratios, and a formal-variable polynomial pigeonhole argument that at least one of $K=O(D^2\log D)$ consecutive scales $[R_k,R_k^{20}]$ is clean.

\paragraph{Related work.}
Our results build on \citet{daskalakis2019last}, \citet{wei2021linear}, \citet{cai2024fast}, \citet{cai2026separation}, and \citet{lazarsfeld2026when}. While \citet{lazarsfeld2026when} prove a constant duality-gap lower bound (Theorem~K.1(2)) from non-uniform initialization, \Cref{thm:three,thm:blocks} hold from exact uniform initialization. For general $A\in[-1,1]^{m\times n}$ without uniqueness or interiority, \citet{orabona2026last} (Theorem~2, Section~6.1, Appendix~A) proved pointwise asymptotic last-iterate convergence of OMWU from full-support starts for a common step size ($\eta\le 1/4 < 1/(3L)$ with $L=1$ in $\sqrt{\norm{p}_1^2+\norm{q}_1^2}$). Since $h_T(A):=\min_{1\le t\le T} G(\bx_t(A))$ is continuous on $[-1,1]^{m\times n}$ and decreases pointwise to $0$, Dini's theorem implies qualitative uniform best-iterate convergence $\sup_A h_T(A)\to 0$ without a rate; \Cref{thm:upper} upgrades this to an explicit polynomial rate. The exponential slowdown also parallels fictitious play \cite{daskalakis2014counter}, via a distinct log-space momentum mechanism.

\paragraph{Initialization conventions.}
Writing $\bx=(p,q)$ and $F(p,q)=(-Aq, A^\top p)$, \citet{lazarsfeld2026when} set $\bx_{-1}=\bx_0=u$ (uniform), giving $\bx_1 = \Soft(\eta F u)$, whereas \citet{cai2026separation} (Section~2.2) use zero initial prediction, giving $\bx_1=u$ and $\bx_2=\Soft(2\eta F u)$. Theorems~\ref{thm:three}--\ref{thm:three-upper} adopt repeated-uniform initialization verbatim; \Cref{lem:upper-cai} extends \Cref{thm:upper} to zero initial prediction, and \Cref{prop:random} and \Cref{lem:random-high-d} hold under both conventions.

\section{Preliminaries and Shared Energy Identities}\label{sec:prelim-energy}

Throughout this section and \Cref{app:upper,app:three-upper}, boldface $\bx_t = (p_t,q_t) \in W = \DeltaSimp_m\times\DeltaSimp_n$ denotes the joint strategy profile and $\bX_k = \sum_{t=1}^k \bx_t$ its prefix sum ($\bX_0 = 0$). Define the skew-symmetric game operator $F = \bigl(\begin{smallmatrix} 0 & -A \\ A^\top & 0 \end{smallmatrix}\bigr)$, so that
\[
  G(\bx) = \max_{z\in W} z^\top F \bx = \max_{j\in[n]}(A^\top p)_j - \min_{i\in[m]}(Aq)_i.
\]
Let $\Soft(h)$ apply softmax separately to row and column coordinates, $\LSE(h)=\log\sum_i e^{h_{p,i}}+\log\sum_j e^{h_{q,j}}$, and $\KL(z\|r) = \KL(z_p\|r_p)+\KL(z_q\|r_q)$. With $\bx_{-1}=\bx_0=u$ (uniform), set $h_1=0$, $r_t=\Soft(h_t)$, and $h_{t+1}=h_t+\eta F \bx_t$. Then \eqref{eq:omwu} is equivalent for all $t\ge 1$ to
\begin{equation}\label{eq:omwu-dual}
  \bx_t \;=\; \Soft\!\big(h_t + \eta F \bx_{t-1}\big), \qquad h_{k+1} = \eta F \bX_k.
\end{equation}

\begin{lemma}[Shared Energy Dissipation and Prefix Bounds]\label{lem:energy}
Let $0<\eta\le 1/4$ and $A\in[-1,1]^{m\times n}$. Set $a_t = \KL(\bx_t\|r_t)$, $b_t = \KL(\bx_{t-1}\|r_t)$, $\Psi_t(z)=\KL(z\|r_t)+b_t$, and $E_t = \LSE(h_t)+b_t$. Then $b_1=0$, $E_1=\log(mn)$, and for every $t\ge 1$ and $z\in W$:
\begin{equation}\label{eq:energy-step}
\begin{aligned}
  b_{t+1} &\le 2\eta^2(a_t+b_t),\\
  \Psi_{t+1}(z) &\le \Psi_t(z) - \eta z^\top F \bx_t - (1-4\eta^2)(a_t+b_t),
\end{aligned}
\end{equation}
and $E_{t+1} \le E_t - (1-4\eta^2)(a_t+b_t)$. Consequently, for every $k\ge 1$ and $z\in W$,
\begin{equation}\label{eq:energy-sum}
\begin{gathered}
  \sum_{t\ge 1}(a_t+b_t) \le 2\log(mn), \qquad
  G(\bX_k/k) \le \frac{\log(mn)}{\eta k}, \\
  \sum_{t\ge 1}\norm{\bx_t-\bx_{t-1}}_2^2 \le 8\log(mn), \\
  \Psi_{k+1}(z) \le \log(mn)+\eta k G(z).
\end{gathered}
\end{equation}
In particular, at any Nash equilibrium $z^*$ ($G(z^*)=0$), $\KL(z^*\|\bx_t)\le \KL(z^*\|r_t) + 4\eta \le \log(mn) + 4\eta$ for all $t\ge 1$.
\end{lemma}

\begin{proof}
Define $\norm{u}_\oplus^2 = \norm{u_p}_1^2 + \norm{u_q}_1^2$ and dual norm $\norm{v}_{\oplus,*}^2 = \norm{v_p}_\infty^2 + \norm{v_q}_\infty^2$. Since $|A_{ij}|\le 1$, $\norm{Fu}_{\oplus,*}\le \norm{u}_\oplus$. Player-wise Pinsker gives $\frac{1}{2}\norm{\bx-\mathbf{y}}_\oplus^2 \le \KL(\bx\|\mathbf{y})$. For any score perturbation $v$, $\nabla^2\LSE$ has quadratic form equal to the sum of player-wise variances, at most $\norm{v}_{\oplus,*}^2$, so $\KL(\Soft(h)\|\Soft(h+v)) = \LSE(h+v)-\LSE(h)-\Soft(h)^\top v \le \frac{1}{2}\norm{v}_{\oplus,*}^2$. Applying this to $h_t+\eta F\bx_{t-1}$ and $h_t+\eta F\bx_t$ gives
\begin{align*}
  b_{t+1} &\le \tfrac{1}{2}\eta^2\norm{F(\bx_t-\bx_{t-1})}_{\oplus,*}^2 \\
  &\le \eta^2\!\big(\norm{\bx_t-r_t}_\oplus^2 + \norm{\bx_{t-1}-r_t}_\oplus^2\big)
  \le 2\eta^2(a_t+b_t),
\end{align*}
and likewise $\norm{\bx_t-\bx_{t-1}}_2^2 \le 4(a_t+b_t)$. Since $\bx_t^\top F \bx_t = 0$ by skew-symmetry, direct subtraction gives $b_{t+1}-a_t = \LSE(h_{t+1})-\LSE(h_t)$, whence $\Psi_{t+1}(z)-\Psi_t(z) = -\eta z^\top F \bx_t + 2b_{t+1}-a_t-b_t$, yielding \eqref{eq:energy-step}. Since $1-4\eta^2\ge 3/4$ for $\eta\le 1/4$, telescoping $E_t$ gives the summability bounds and $0\le \eta k G(\bX_k/k)=\max_z z^\top h_{k+1}\le \LSE(h_{k+1})\le E_1=\log(mn)$. Summing \eqref{eq:energy-step} using $-z^\top F \bx_t = \bx_t^\top F z \le G(z)$ gives the bound on $\Psi_{k+1}(z)$. Shifting scores from $h_t$ to $h_t+\eta F \bx_{t-1}$ changes each player's log-probabilities by at most $2\eta$, giving $\KL(z^*\|\bx_t)\le \KL(z^*\|r_t)+4\eta\le \log(mn)+4\eta$.
\end{proof}

\section{Three-Action Counterexample: Refuting \texorpdfstring{$\Otilde(T^{-1/2})$}{O-tilde(T\string^(-1/2))}}\label{sec:three}

In this section $x_t, y_t \in \DeltaSimp_3$ denote the row and column strategies (distinct from boldface $\bx_t$ of \Cref{sec:prelim-energy}). Write $U = -A$ so that the row player $x\in\DeltaSimp_3$ maximizes $U(x,y)$ and the column player $y\in\DeltaSimp_3$ minimizes $U(x,y)$. Fix $a = 1/10$. For any real $L\ge 12$, define
\begin{equation}\label{eq:three-game}
\begin{aligned}
  \eps &= e^{-L}, \qquad \delta = 10 L \eps^2, \\
  U(x,y) &= \eps(x_1 - a)(y_1 - a) + (x_3 - \delta)(\eps - y_3),
\end{aligned}
\end{equation}
with $U_{ij}=U(e_i,e_j)$ and loss matrix $A=-U$.

\begin{theorem}[Three-Action Best-Iterate Lower Bound]\label{thm:three}
Fix any constant step size $0<\eta\le 1/320$ (e.g., $\eta=3/1000$). For every real $L\ge 12$, the game $A=-U$ from \eqref{eq:three-game} satisfies $A\in[-1,1]^{3\times 3}$, $\norm{A}_2\le 1+6\eps$ (so $\eta$ satisfies Assumption~1 of \cite{lazarsfeld2026when}), and admits the unique fully mixed Nash equilibrium
\[
  x^* = (a,\, 1-a-\delta,\, \delta), \qquad y^* = (a,\, 1-a-\eps,\, \eps).
\]
Starting from $x_{-1}=x_0=y_{-1}=y_0=(\frac{1}{3},\frac{1}{3},\frac{1}{3})$ under \eqref{eq:omwu}, let
\begin{equation}\label{eq:TL}
  T_L \;=\; \left\lfloor \frac{1}{2000\,\eta\,\eps\,\delta} \right\rfloor \;=\; \left\lfloor \frac{e^{3L}}{20000\,\eta\,L} \right\rfloor.
\end{equation}
Then every integer iterate $1\le t\le T_L$ satisfies $G(x_t,y_t) \ge \eps/200$. Consequently, for all sufficiently large integers $T$,
\[
  B^{\mathrm{int}}_{3,3}(T;\eta) \;=\; \Omega_\eta\!\big((T\log T)^{-1/3}\big),
\]
refuting $\Otilde(T^{-1/2})$ for any fixed polylogarithmic factor. Moreover, selecting $L$ via $H=1/200$ yields a single matrix $A_T$ per horizon $T$ that simultaneously witnesses the lower bound for \emph{every} admissible constant step size $0<\eta\le (216\norm{A_T}_2+36)^{-1}$ chosen after seeing $A_T$.
\end{theorem}

\begin{figure}[t]
  \centering
  \includegraphics[width=0.95\textwidth]{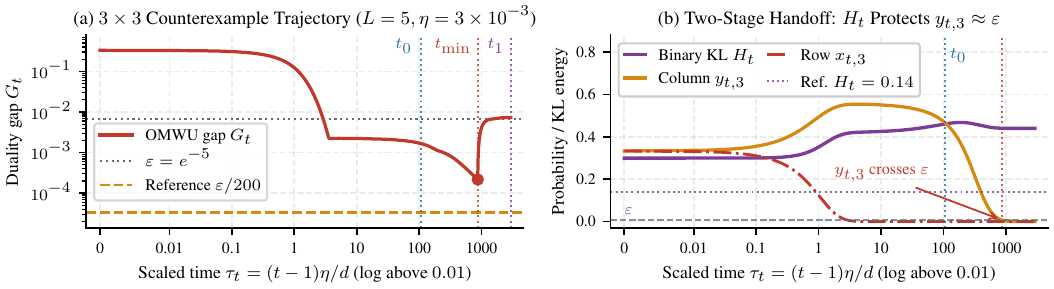}
  \vspace{-2pt}
  \caption{\textbf{The $3\times 3$ handoff in scaled time} ($L=5<12$, $\eta=0.003$, $t_0=106{,}667$, $t_1=2{,}936{,}863$). \textbf{(a)} At $t_{\min}=869{,}141$, $G_t$ reaches $G_{\min}=2.17\times 10^{-4}$ ($6.45\times\eps/200$), then rebounds above $\eps$. \textbf{(b)} $x_{t,3}$ enters a log-pit ($s_{\min}\approx -470$). The binary KL energy $H_t = \DBer(a\|x_{t,1})+\DBer(a\|y_{t,1}) > 0.299$ (ref.\ $0.14$) protects the gap as $y_{t,3}$ first crosses $\eps$ at $t=869{,}142$.}
  \label{fig:handoff}
  \vspace{-5pt}
\end{figure}

\begin{proof}
\textbf{Step 1: Game structure and equilibrium uniqueness.}
Direct substitution gives $U(x^*,y)=U(x,y^*)=0$ identically for all $x,y\in\DeltaSimp_3$, so the game value is $0$ and $(x^*,y^*)$ is a fully mixed Nash equilibrium. Any optimal column strategy $y$ obeys $Uy\le 0$; left-multiplying by $x^*>0$ gives $Uy=0$. Subtracting row~2 from rows~1 and~3 gives $\eps(y_1-a)=0$ and $\eps-y_3=0$, uniquely fixing $y=y^*$ (symmetrically $x=x^*$), excluding all boundary equilibria. For norms, $U_{33}=a^2\eps-(1-\delta)(1-\eps)\in(-1,-0.99)$, while $|U_{ij}|\le 2\eps$ for $(i,j)\neq(3,3)$. Splitting off $U_{33}e_3e_3^\top$ bounds the residual Frobenius norm by $2\sqrt{8}\,\eps<6\eps$, so $|A_{ij}|\le 1$ and $\norm{A}_2\le 1+6\eps$. Thus $(216\norm{A}_2+36)^{-1}\ge (252+1296 e^{-12})^{-1} > 1/320 \ge \eta$.

\smallskip\noindent\textbf{Step 2: Log-ratios and universal gap lower bounds.}
Set $X_t=x_{t,1}-a$ and $Y_t=y_{t,1}-a$. Taking action~2 as reference, define the four log-ratios $u_t = \log(x_{t,1}/x_{t,2})$, $v_t = \log(y_{t,1}/y_{t,2})$, $s_t = \log(x_{t,3}/x_{t,2})$, and $w_t = \log(y_{t,3}/y_{t,2})$, with per-step relative payoffs $r_u=\eps Y_t$, $r_v=-\eps X_t$, $r_s=\eps-y_{t,3}$, and $r_w=x_{t,3}-\delta$. From \eqref{eq:omwu-dual} with $z_0=0$, each pair $(z,r)$ obeys
\begin{equation}\label{eq:log-rec}
\begin{aligned}
  z_t &= \eta\!\Big(\sum_{j=0}^{t-1} r_j + r_{t-1} - r_0\Big),\\
  \Delta z_t &:= z_{t+1}-z_t = \eta(2r_t - r_{t-1}).
\end{aligned}
\end{equation}
Comparing against $(x^*,y^*)$ by shifting mass $a$ between actions~1 and~2 on each side, or shifting row mass from action~2 to action~3 against $y^*$, yields two trajectory-independent gap lower bounds:
\begin{equation}\label{eq:two-gaps}
  G_t \;\ge\; a\eps\big(|X_t|+|Y_t|\big),
  \qquad
  G_t \;\ge\; (1-a-\delta)(\eps - y_{t,3}).
\end{equation}

\smallskip\noindent\textbf{Step 3: Driving row action~3 into the log-pit.}
\Cref{fig:handoff} illustrates the two-stage handoff at $L=5$. Define three deterministic checkpoints $t_0 = \lceil 64L/\eta \rceil$, $t_M = \lfloor 1/(\eta\delta) \rfloor$, and $t_1 = \lceil 4L/(\eta\delta) \rceil$. For $L\ge 12$ and $\eta\le 1/200$, $2000(4L+2\eta\delta)\eps < 1$, so $t_0 < t_M < t_1 < T_L$.

\emph{Early phase ($0\le t\le t_0$):} By \eqref{eq:log-rec}, $|u_t|,|v_t|\le 2\eta\eps t_0 \le 0.01$ and $w_t\ge -\eta\delta t_0-\eta \ge -0.01$, implying $y_{t,3}\ge 0.32$ throughout $0\le t\le t_0$. Hence $r_{s,j} = \eps - y_{j,3} \le -0.31$, so \eqref{eq:log-rec} gives $s_t\le -0.31\eta t + \eta \le 0.005$ and $x_{t,3}\le 0.51 e^{-0.31\eta t}$. Using $|u_t|\le 0.01$ and $s_t\le 0.005$ gives $x_{t,1} \ge e^{-0.01}/(1+e^{-0.01}+e^{0.005}) > 0.32$. Thus $|X_t|\ge 0.22$ and \eqref{eq:two-gaps} yields $G_t \ge 0.022\eps > \eps/200$ for all $1\le t\le t_0$. Summing the geometric bound on $x_{j,3}$ gives $\eta\sum_{j=0}^{t_0-1} x_{j,3} \le 0.51(\eta + 1/0.31) < 1.66$, hence $w_{t_0} \le 1.67$.

\emph{Pit persistence ($t_0-1 \le t \le T_L$):} By \Cref{lem:energy}, $\KL(y^*\|y_t)\le 2\log 3 + 4\eta < 3$ for all $t\ge 1$, so $-(1-a-\eps)\log y_{t,2} \le 3 + \log 3$ and hence $y_{t,2} \ge e^{-5}$. For $t\le t_M$, $w_t \ge -\eta\delta t_M - \eta \ge -1.01$, so $y_{t,3} = y_{t,2} e^{w_t} \ge e^{-6.01}$. For $t_0-1\le t\le t_M$, dropping non-positive payoffs after $t_0-1$ in \eqref{eq:log-rec} gives $s_t \le -0.31\eta(t_0-1)+\eta \le -19L$ (and $s_{t_0-2}\le -19L$). For $t_M \le t \le T_L$, counting only the first $t_M$ losses gives
\[
  s_t \;\le\; \eta\eps T_L - \eta t_M e^{-6.01} + \eta \;\le\; -\frac{1}{2000\delta} \;\le\; -19L.
\]
Hence $x_{t,3}\le e^{s_t}\le \eps^{18}$ for all $t_0-1\le t\le T_L$. Consequently, for $t_0 \le t < T_L$, $\Delta w_t = \eta(2x_{t,3}-x_{t-1,3}-\delta) < 0$, so $w_t$ is strictly decreasing on $[t_0, T_L]$. Substituting $r_{w,j}=x_{j,3}-\delta$ into \eqref{eq:log-rec} (the two $-\delta$ terms in $r_{w,t-1}-r_{w,0}$ cancel) yields
\begin{align*}
  w_t &= \underbrace{\eta\sum_{j=0}^{t_0-1} x_{j,3}}_{\le 1.66}
       + \underbrace{\eta\sum_{j=t_0}^{t-1} x_{j,3}}_{\le \eta T_L\eps^{18}}
       - \eta\delta t + \eta(x_{t-1,3}-x_{0,3}) \\
      &\le 1.67 + \eta T_L \eps^{18} - \eta\delta t.
\end{align*}
For every $t_1\le t\le T_L$, $\eta\delta t\ge 4L$ while $1.67 + \eta T_L\eps^{18}\le 1.67 + \eps^{15}/(20000L) < L$, so $w_t \le -3L$ and $y_{t,3}\le \eps^3$. By \eqref{eq:two-gaps}, $G_t \ge (0.9-\delta)(\eps-\eps^3) > \eps/200$ for all $t_1\le t\le T_L$.

\smallskip\noindent\textbf{Step 4: Binary KL oscillation preserves the handoff ($t_0\le t\le t_1$).}
Let $\phi(z)=\log(1+e^z)$ and $\sigma=\phi'$. The effective binary logits for actions~1 and~2 are $U'_t = u_t - \phi(s_t)$ and $V'_t = v_t - \phi(w_t)$, so $x_{t,1}=\sigma(U'_t)$ and $y_{t,1}=\sigma(V'_t)$. Define the binary KL energy $H_t = \DBer(a\|x_{t,1}) + \DBer(a\|y_{t,1})$. As a function of $z$, $\DBer(a\|\sigma(z)) = \phi(z)-az + \text{const}$ is convex with derivative $\sigma(z)-a$. At $t_0$, $x_{t_0,1}\ge 0.497$, giving $H_{t_0}\ge \DBer(0.1\|0.497) > 0.35$. By convexity and \eqref{eq:log-rec},
\begin{align*}
  H_{t+1}-H_t
  &\ge X_t\Delta U'_t + Y_t\Delta V'_t \\
  &= \eta\eps\big[X_t(Y_t-Y_{t-1}) - Y_t(X_t-X_{t-1})\big] \\
  &\quad - X_t\Delta\phi(s_t) - Y_t\Delta\phi(w_t),
\end{align*}
where the first-order terms $\pm\eta\eps X_t Y_t$ cancel identically. On $[t_0, t_1-1]$, $\Delta\phi(w_t)\le 0$ ($w_t$ is decreasing) and $Y_t = y_{t,1}-a \ge -a$, so $-Y_t\Delta\phi(w_t) \ge a\Delta\phi(w_t) = -a|\Delta\phi(w_t)|$. Telescoping across $[t_0,t_1-1]$ costs at most $a\sum_{t=t_0}^{t_1-1} |\Delta\phi(w_t)| \le a\phi(w_{t_0}) \le 0.1\,\phi(1.67) < 0.185$.
From $t_0-1$ to $t_1-1$, $|\Delta u_t|,|\Delta v_t|\le 3\eta\eps$, $|\Delta w_t|\le \eta(\delta+3\eps^{18})\le \eta\eps$, and $|\Delta\phi(s_t)|\le 3\eta\eps^{18}$ (using $s_{t_0-2}\le -19L$). Since $\sigma$ is $\frac{1}{4}$-Lipschitz, $|X_t-X_{t-1}|,|Y_t-Y_{t-1}|\le \eta\eps$. Summing over $t_1-t_0 \le t_1$ steps yields, for every $t_0\le t\le t_1$,
\[
  H_t \;\ge\; 0.35 - 0.185 - 2\eta^2\eps^2 t_1 - 3\eta\eps^{18} t_1 \;>\; 0.14,
\]
since $2\eta^2\eps^2 t_1 = 2\eta^2\eps^2 \lceil 4L/(10\eta L\eps^2)\rceil \le 0.8\eta + 2\eta^2\eps^2 < 0.0041$. Finally, if $|X_t|+|Y_t|\le 0.05$, then $H_t \le 2\max_{p\in\{0.05,0.15\}}\DBer(0.1\|p) < 0.05$, contradicting $H_t>0.14$. Thus $|X_t|+|Y_t|>0.05$, and \eqref{eq:two-gaps} gives $G_t > 0.005\eps = \eps/200$ on $[t_0,t_1]$.

\smallskip\noindent\textbf{Step 5: Rate inversion and post-matrix step sizes.}
Since $L \mapsto e^{3L}/(20000\eta L)$ is continuous and strictly increasing to $\infty$ on $[12,\infty)$, every sufficiently large integer $T$ satisfies $T_L=T$ for some $L = \frac{1}{3}\log(20000\eta T) + \frac{1}{3}\log\log T + O(1)$, giving $\eps = \Theta_\eta((T\log T)^{-1/3})$. Since every estimate in Steps~3--4 holds for all $0<\eta\le H:=1/200$ and $\norm{A}_2\ge |A_{33}|>0.99$ forces every admissible step size of Assumption~1 to obey $\eta < H$, choosing $L$ via $H$ ensures $T_L(\eta)\ge T_L(H)=T$ for every admissible constant $\eta$ chosen after inspecting $A_T$.
\end{proof}

\begin{remark}[Tighter constant and numerical observations]\label{rem:tight-const}
Maximizing $\DBer(0.1\|p)+\DBer(0.1\|q)$ over $|p-0.1|+|q-0.1|\le 0.09$ gives $<0.145$, whereas the proof yields $H_t>0.1609$, lifting the all-iterate floor from $\eps/200$ to $0.009\eps$ without changing the game. \Cref{fig:algo-relay}(a) compares OMWU with single-projection reflected gradient and epoch restarts at $L=5$, and \Cref{fig:scaling-app} (\Cref{app:extensions}) illustrates finite-horizon scaling across $L=3.5\text{--}5.5$ (all below the asymptotic threshold $L\ge 12$).
\end{remark}

\section{Exponential Dimensional Collapse via Multi-Block Relays}\label{sec:blocks}

We next show that the $3\times 3$ slowdown is not a one-time drop: as the action dimension $d$ grows, the achievable uniform best-iterate exponent decays at least exponentially in $d$.

\begin{theorem}[Multi-Block Dimensional Lower Bound]\label{thm:blocks}
Fix any constant step size $0<\eta\le 1/2048$. Set $k = \lfloor (d-3)/7 \rfloor$ for odd integers $d\ge 3$ (padding the remaining $d-3-7k\in\{0,\dots,6\}$ actions with single-action zero blocks), and $k = \lfloor (d-5)/7 \rfloor$ for even integers $d\ge 6$ (splitting the remaining $l=d-3-7k\ge 2$ actions into one or two symmetric padding blocks of size at most $8$ so that the total block count $r$ is odd; see \Cref{app:blocks}). There exists a universal constant $c_* > 0$ such that for all horizons $T$ satisfying $\eta T / d \ge 10^{33}$, there is a $d\times d$ game $A\in[-1,1]^{d\times d}$ with a unique fully mixed Nash equilibrium (and satisfying Assumption~1 for $\eta$) such that
\begin{equation}\label{eq:blocks-rate}
  \min_{1\le t\le T} G(p_t,q_t) \;\ge\; \frac{c_*}{d}\left(\frac{\eta T}{d}\right)^{-2^{-(k+1)}}.
\end{equation}
Thus $p_d^{\mathrm{int}} \le 2^{-(k+1)} = 2^{-\Omega(d)}$ for all $d\ge 3$ except $d=4$, while \Cref{lem:lift-three} gives $p_d^{\mathrm{int}} \le 1/3$ for every $d\ge 3$ (including $d=4$). Consequently, no dimension-independent constant $p>0$ satisfies $B^{\mathrm{int}}_{d,d}(T;\eta)=O_{d,\eta}(T^{-p})$ for all $d\ge 2$.
\end{theorem}

\begin{figure}[t]
  \centering
  \includegraphics[width=0.95\textwidth]{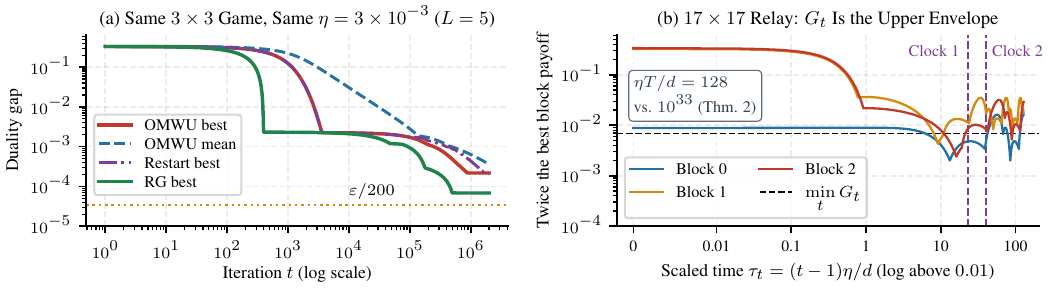}
  \vspace{-2pt}
  \caption{\textbf{Finite-horizon runs.} \textbf{(a)} In the $3\times 3$ game ($L=5$, $\eta=0.003$, $T=2\times 10^6$), OMWU's minimum gap is $3.19$ times that of reflected gradient (RG) \citep[Thm.~3]{cai2023accelerated}. Every $10^5$ steps, restarted OMWU resets both states to the preceding epoch's mean. \textbf{(b)} In the $17\times 17$ relay ($T=4{,}456{,}448$, $\eta=1/2048$, $c=2/25$, $\alpha=729/3200$, $D_0=2187/1280$, $\delta=(1/10,3/40,27/640)$), the block curves $2\max_{i\in b}(Mp_t)_i$ have upper envelope $G_t$. At $\beta=1/(17T^2)\approx 2.96\times 10^{-15}$, the maximum direct-logit discrepancy is $1.01\times 10^{-17}$. The black dashed line marks $\min_t G_t\approx 0.00688645$ at $t=381{,}337$. Block~1 leads across both proof interval boundaries (purple, $t=793{,}153$ and $1{,}410{,}049$).}
  \label{fig:algo-relay}
  \vspace{-5pt}
\end{figure}

\paragraph{Explicit relay block and coupling structure.}
Full algebraic certificates and coupling bounds appear in \Cref{app:blocks} (illustrated in \Cref{fig:hero}(b) and \Cref{fig:algo-relay}(b)). Define the $3\times 3$ skew-symmetric core matrix $B$ and its unique probability nullvector $\pi$ ($\ker B=\R\pi$):
\begin{equation}\label{eq:core-B}
  B = \begin{pmatrix} 0 & -1 & 1 \\ 1 & 0 & -1/4 \\ -1 & 1/4 & 0 \end{pmatrix},
  \qquad
  \pi = \frac{1}{9}(1,4,4)^\top.
\end{equation}
For a small constant $c>0$ and scale parameter $\delta>0$, define the $7\times 7$ skew-symmetric relay block $D(\delta)$ partitioned into three core actions $C$, one suppressor $H$, and three observers $O$ (with $u=(1,1,1)^\top$, $J=uu^\top$):
\begin{equation}\label{eq:seven-block}
  D(\delta) \;=\; \begin{pmatrix}
    \delta B & \delta u & cB - \delta^2 J \\
    -\delta u^\top & 0 & u^\top \\
    cB + \delta^2 J & -u & 0
  \end{pmatrix}.
\end{equation}
Each $D(\delta)$ has one-dimensional strictly positive kernel spanned by $(\pi,\delta^2,\delta\pi)^\top$. For odd $d\ge 3$, the block-diagonal matrix $M_0$ is the direct sum of the starter core $\delta_0 B$, $k=\lfloor(d-3)/7\rfloor$ relay blocks $D(\delta_1),\dots,D(\delta_k)$, and $d-3-7k$ single-action zero blocks (yielding an odd total block count $r$). Letting $W\in\{0,1\}^{d\times r}$ be the action-to-block indicator matrix and $K\in\{-1,0,1\}^{r\times r}$ the directed $r$-cycle adjacency matrix minus its transpose, we set $A=-M$ where
\begin{equation}\label{eq:coupled-M}
  M \;=\; M_0 + \beta W K W^\top, \qquad \beta \;=\; \frac{1}{dT^2}.
\end{equation}
Because $r$ is odd, $\ker K = \R\ones_r$, which locks the block nullspaces into a unique one-dimensional strictly positive global kernel and hence a unique fully mixed Nash equilibrium $p^*$.

\paragraph{Proof architecture (\Cref{app:blocks}).}
Under the scaled clock $\tau_t = (t-1)\eta/d$, \Cref{lem:energy} controls global softmax drift so every block slice stays within a universal factor $K_0=1000$ of its uncoupled exponential weight. Stage~$0$ ($\delta_0 B$) maintains gap $\Omega(\delta_0/d)$ on $[0,\alpha/\delta_0^2]$. In each relay $D(\delta_j)$, suppressor $H_j$ initially pushes observers $O_j$ into a log-pit of depth $-\Omega(1/\delta_j)$; eliminating $Bq_C$ proves observers remain trapped throughout $\tau_t\le 1/\delta_j^2$, while core KL divergence $V_t=\KL(\pi\|z_t)$ stays $\ge V_*/2$, yielding a profitable observer deviation $\ge c q_*\rho/2$ across $[D_0/\delta_j,\alpha/\delta_j^2]$. Chaining $\delta_j = A_0\delta_{j-1}^2$ ($A_0=D_0/\alpha$) tiles $[0,\eta T/d]$ seamlessly, squaring the horizon and halving the exponent with each block. For even $d\ge 6$, symmetric padding blocks $I_s - \frac{1}{s}\ones_s\ones_s^\top$ keep total block count $r$ odd, vanish identically along the uniform-start trajectory, and preserve uniqueness.

\section{Fixed-Dimension Upper Bound, Scale Barrier, and Random-Iterate Separation}\label{sec:upper}

Does OMWU lose uniform polynomial best-iterate convergence altogether once $d\ge 3$, or does every fixed dimension retain a positive polynomial exponent? To answer this cleanly without forward references, we first introduce the clean-scale criterion used by both our upper bound (\Cref{thm:upper}) and our scale-barrier lower bound (\Cref{prop:barrier}).

Recall from \Cref{lem:energy} that $G(\bX_k/k) \le \log(mn)/(\eta k)$ for all $k\ge 1$, so setting $C_0 := \max(1,\lceil \log(mn)/\eta\rceil)$ yields $G(\bX_k/k) \le C_0/k$. For $\delta\ge 0$, define the coordinate activity envelope $\lambda_i(\delta) := \max\{z_i : z\in W,\, G(z)\le \delta\}$. For any support $S=(S_p,S_q)$ with $S_p,S_q\neq\emptyset$, let $P_S$ be the orthogonal projection subtracting each player's arithmetic mean on $S$ (each block of size $s$ is $I_s - \frac{1}{s}\ones_s\ones_s^\top$), and set $H_S := P_S F_{SS} P_S$.

\begin{definition}[Clean scale]\label{def:clean-scale}
For any real $R\ge 10D$, set $L := R^{20}$. We call $[R,L]$ \emph{clean} (for $A$ and $C_0$) if both conditions hold.
\begin{enumerate}
  \item For every coordinate $i\in[D]$, either $\lambda_i(C_0/L)\ge 1/R$ or $\lambda_i(C_0/L)\le 2R/L$.
  \item For every support $S=(S_p,S_q)$ with $S_p,S_q\neq\emptyset$, every singular value of $H_S$ lies in $[0,1/L]\cup[1/R,\infty)$.
\end{enumerate}
Otherwise $[R,L]$ is called \emph{bad}.
\end{definition}

\begin{theorem}[Uniform Fixed-Dimension Polynomial Upper Bound]\label{thm:upper}
Let $m,n\ge 1$, $D=m+n$, $k=\lceil 8D^2\log_2(2D)\rceil$, and $K=2k$. For \emph{every} matrix $A\in[-1,1]^{m\times n}$ (allowing boundary or non-unique Nash equilibria), every fixed $0<\eta\le 1/4$, and every integer $T\ge 1$, OMWU from repeated uniform initialization satisfies
\begin{equation}\label{eq:upper-rate}
  \min_{1\le t\le T} G(p_t,q_t) \;\le\; \left(\frac{D}{\eta}\right)^{O(1)} T^{-20^{-K}},
\end{equation}
where $20^{-K} = 2^{-O(D^2\log D)}$.
\end{theorem}

\paragraph{Proof overview (\Cref{app:upper}).}
The proof decouples dynamics from algebra via \Cref{def:clean-scale}. On a clean scale $[R,L]$ with $R$ an even integer, active support $S=\{i:\lambda_i(C_0/L)\ge 1/R\}$ and $O=S^c$, strong singular directions of $H_S$ ($\ge 1/R$) have bounded prefix sums and square-summable increments (\Cref{lem:energy}), so summation by parts bounds their error by $CRN^{3/4}$. Along near-kernel directions ($\le 1/L$), single-iterate projection can yield negative entries and undefined KL; instead, we project \emph{cumulative} mass and add $M=O(R^3)$ copies of an approximate-equilibrium witness $b$ to form a strictly positive moving comparator $z_k=(Mb+B_k)/(M+k)$. Telescoping $n_t\Psi_t(z_t)$ over $N=R^{16}$ steps yields $\frac{2}{N}\sum_{N/2<t\le N} G(\bx_t)\le C/R$. Second, treating $(A,C_0)$ as $s=mn+1\le D^2$ formal variables, every Condition~1 failure yields an LP basis-root or intercept certificate (by concavity of $v\mapsto\lambda_i(C_0 v)$), and every Condition~2 failure yields a Cramer/Schur minor-ratio certificate in $[1/(DL), D/R]$. A formal-variable polynomial pigeonhole argument forces at least one of $K=2k$ consecutive scales $R_{j+1}=R_j^{20}$ to be clean.

\begin{theorem}[Explicit $3\times 3$ Polynomial Upper Bound]\label{thm:three-upper}
For each fixed $0<\eta\le 1/4$ there is a finite $C_\eta$ such that, for every integer $T\ge 1$, OMWU from repeated uniform initialization satisfies
\begin{equation}\label{eq:three-upper}
  B^{\mathrm{all}}_{3,3}(T;\eta)\le C_\eta T^{-1/28}.
\end{equation}
This holds for all $A\in[-1,1]^{3\times 3}$, including singular matrices and games with boundary or nonunique equilibria.
\end{theorem}

\paragraph{Proof idea (\Cref{app:three-upper}).}
Each player has two nonreference actions. A persistent gap forces two frequent deviations. The rarer one limits how often the other loses, forcing high gain variance. Conditioning or a face comparison on shorter prefixes rules this out.

\begin{proposition}[Quadratic Scale Barrier for Preset-Start Coordinate Criteria]\label{prop:barrier}
For every integer $r\ge 1$, every $C_0\ge 1$, and every instance-independent real starting scale $R_0\ge 64rC_0$ with schedule $R_{k+1}=R_k^{20}$, there exists a game of total dimension $D=4r+2$ with $A\in[-1,1]^{(2r+1)\times(2r+1)}$ and a unique interior Nash equilibrium such that every scale $[R_k,R_{k+1}]$ for $0\le k < r^2$ fails Condition~1 of \Cref{def:clean-scale} (i.e., $\lambda_i(C_0/L)\notin [0,2R/L]\cup[1/R,1]$ for $R=R_k,L=R_{k+1}$). Hence any proof certifying a clean scale via Condition~1 of \Cref{def:clean-scale} from an instance-independent preset starting scale $R_0$ along $R_{j+1}=R_j^{20}$ requires $K=\Omega(D^2)$ consecutive scales in the worst case along the family $D=4r+2$.
\end{proposition}

\Cref{prop:barrier} (\Cref{app:barrier}) shows the $D^2$ prefix-length factor in \Cref{thm:upper} is unavoidable for preset-start proofs via Condition~1 of \Cref{def:clean-scale} along $R_{j+1}=R_j^{20}$. We next close the uniform random-iterate rate for all $d\ge 2$.

\begin{proposition}[Tight $2\times 2$ Uniform Random-Iterate Lower Bound]\label{prop:random}
Fix $\eps=0.01$ and $0<\eta\le 1/2$. For all sufficiently large $T$, set $\delta = 20/(\eta T)\le 0.001$ and define $U(x,y)=(x-\delta)(\eps-y)$ on $\DeltaSimp_2\times\DeltaSimp_2$, where $x,y\in[0,1]$ denote the first-action probabilities (equivalent loss $A=(1-\delta)\eps - U \in [0,1]^{2\times 2}$ and unique interior equilibrium $(\delta,\eps)$). Under \emph{both} repeated-uniform initialization \cite{lazarsfeld2026when} and zero-prediction OFTRL initialization \cite{cai2026separation}, every iterate in the final third $\lceil 2T/3 \rceil \le t \le T$ satisfies $G(x_t,y_t) > 0.007$, whence
\[
  \frac{1}{T}\sum_{t=1}^T G(x_t,y_t) \;>\; 0.002 \;=\; \Theta(1).
\]
\end{proposition}

\Cref{prop:random} (\Cref{app:random}) sharpens the $\Omega(1/\log T)$ random-iterate lower bound of \citet{cai2026separation} to $\Theta(1)$ under both initializations. For $2\times 2$ games with a unique fully mixed equilibrium, OMWU from repeated uniform initialization with $0<\eta\le 1/512$ achieves worst-case gaps of $O(1/T)$ for the average iterate, $\Otilde(T^{-1/2})$ for the best iterate, and $\Theta(1)$ for a uniformly random iterate. Under either initialization, \Cref{lem:random-high-d} gives $\frac{1}{T}\sum_{t=1}^T G_t > 0.002/(2d)$ and $G_T=\Omega_d(1)$ on worst-case games for every $d\ge 2$ and $0<\eta\le 1/2048$.

\section{Discussion, Limitations, and Verification}\label{sec:discussion}

\begin{table}[t]
\centering
\caption{\textbf{Roadmap of main results and appendix proofs.}}
\label{tab:roadmap}
\vspace{2pt}
\scriptsize
\setlength{\tabcolsep}{3.5pt}
\renewcommand{\arraystretch}{1.18}
\begin{tabular}{@{}>{\raggedright\arraybackslash}p{0.23\columnwidth}>{\raggedright\arraybackslash}p{0.47\columnwidth}>{\raggedright\arraybackslash}p{0.23\columnwidth}@{}}
\toprule
\textbf{Result} & \textbf{Key Bound / Mechanism} & \textbf{Where} \\
\midrule
Energy id.\ (Lem.~\ref{lem:energy}) & $\sum(a_t+b_t)\le 2\log(mn)$, $G(\bX_k/k)\le C_0/k$ & Sec.~\ref{sec:prelim-energy} \\[2pt]
$3\times 3$ LB (Thm.~\ref{thm:three}) & $\Omega_\eta((T\log T)^{-1/3})$, $\eta\le 1/320$ & Sec.~\ref{sec:three} \\
$d\times d$ LB (Thm.~\ref{thm:blocks}) & $p_d^{\mathrm{int}}\le 2^{-\Omega(d)}$, $7$-action relays & Sec.~\ref{sec:blocks}, App.~\ref{app:blocks} \\
Fixed-$d$ UB (Thm.~\ref{thm:upper}) & $p_d^{\mathrm{all}}\ge 2^{-O(d^2\log d)}$, clean scales & Sec.~\ref{sec:upper}, App.~\ref{app:upper} \\
$3\times 3$ UB (Thm.~\ref{thm:three-upper}) & $O_\eta(T^{-1/28})$, gain variance & Sec.~\ref{sec:upper}, App.~\ref{app:three-upper} \\
Barrier (Prop.~\ref{prop:barrier}) & $\Omega(D^2)$ preset Cond.~1 failures & Sec.~\ref{sec:upper}, App.~\ref{app:barrier} \\
Random (Prop.~\ref{prop:random}) & $\frac{1}{T}\sum G_t > 0.002 = \Theta(1)$ ($2\times 2$) & Sec.~\ref{sec:upper}, App.~\ref{app:random} \\
Closing lemmas & $p_2=\tfrac{1}{2}$; $d\ge 3$ lift; zero-pred; $\Theta_d(1)$ & App.~\ref{app:extensions} \\[3.5pt]
\bottomrule
\end{tabular}
\vspace{-6pt}
\end{table}

\Cref{tab:roadmap} links each result to its proof.

\paragraph{Why three actions help.}
\Cref{thm:upper} tests every support for a separation of singular values. With three actions, \Cref{thm:three-upper} tracks gains relative to each player's most probable action at equilibrium. Suppose the gap stays above $1/R$ for $N$ rounds with $N/R^3\to\infty$. Count a hit when an action beats its reference by at least $1/(4R)$. Outside $O(R^2)$ exceptional rounds, some action must hit. The action with the most hits accumulates positive gains totaling $\Omega(N/R)$, yet its cumulative score is bounded above. On every nonexceptional round when this action loses to its reference, another action must hit. If the second most frequent action hits on a fraction $f$ of rounds, there are only $O(fN)$ such losses. Applying Cauchy--Schwarz to the centered gains on losing rounds gives the variance lower bound $\Omega(1/(R^2f))$ in \eqref{eq:hits}.

If the two actions belong to different players, conditioning on avoiding them yields nearly nonincreasing gains on a shorter prefix. If both belong to one player, removing them leaves only the reference on that side. Comparing play on this face with its running mean bounds the variance from above. A truncation of conditional log odds controls the error when a remaining action has a large negative bias. The factor $1/f$ in the variance lower bound offsets the cost of removing a rare deviation. The three prefix lengths in \eqref{eq:prefixes} have leading powers $8$, $37/2$, and $28$ in $R$. The longest prefix therefore determines the exponent in \eqref{eq:three-upper}.

\paragraph{Limitations and open questions.}
(1) \emph{Optimal exponents.} For three actions, \Cref{thm:three,thm:three-upper} give $1/28\le p_3^{\mathrm{all}}\le p_3^{\mathrm{int}}\le 1/3$. Do the two exponents coincide, and is $1/3$ sharp? For $d\ge4$, the gap $[2^{-O(d^2\log d)}, 2^{-\Omega(d)}]$ remains open. \Cref{prop:barrier} requires $\Omega(D^2)$ scales for preset Condition~1 certificates (\Cref{def:clean-scale}) starting at $R_0\ge 64rC_0$ with $R_{j+1}=R_j^{20}$. Adaptive scales may evade this barrier.

(2) \emph{Simulation scales.} The $3\times 3$ runs in Figures~\ref{fig:handoff}, \ref{fig:algo-relay}(a) and~\ref{fig:scaling-app} span $L=3.5$ to $5.5$. Theorem~\ref{thm:three} applies for $L\ge 12$. The $17\times 17$ relay in Figure~\ref{fig:algo-relay}(b) illustrates both handoffs at a scaled horizon of $\eta T/d=128$. The sufficient threshold in Theorem~\ref{thm:blocks} is $10^{33}$.

(3) \emph{Algorithm class.} Which non-steep Bregman regularizers exhibit the same exponent collapse? Can restarts from individual past iterates recover a dimension-independent polynomial exponent?

For known $T\ge 2$ and $0<\eta\le 1/4$, a single restart from the mean gives an $O(1/T)$ gap. Set both states to $z=\bX_{T-1}/(T-1)$. For each player, the first update reweights each action by $e^{-\eta g_i}$, where $g_i$ is its shortfall from the best response at $z$. Since $1-e^{-\eta g_i}\le\eta g_i$, the total mass removed across both players is at most $\eta G(z)$. Normalization restores that mass, so $\norm{z^+-z}_1\le 2\eta G(z)$. By \eqref{eq:gap-def} and \Cref{lem:energy}, the updated iterate satisfies
\[
  G(z^+)\le (1+2\eta)G(z)\le \frac{(1+2\eta)\log(mn)}{\eta(T-1)}.
\]

\paragraph{Computational verification.}
All proofs are strictly analytical. Companion scripts (Python~3.11 / NumPy / SciPy / SymPy / \texttt{mpmath} / C++17) and figure datasets in the supplementary material check: (i) exact rational/symbolic certificates for \Cref{thm:three,thm:blocks,thm:upper}, block kernels and odd-cycle coupling across $12$ dimensions, LP bases, minor ratios, and \Cref{prop:barrier,prop:random}; (ii) 256-digit \texttt{mpmath} 64-step moving-comparator residuals on near-singular matrices ($\sigma=1/L,1/L^2$; max $9.2901\times 10^{-200} < 9.30\times 10^{-200}$) and 1024-step checks across 7 regimes; and (iii) finite-horizon runs of $3\times 3$ OMWU ($10{,}066{,}088$ steps on the longest default run and $17{,}758{,}447$ on the longest run in \Cref{fig:scaling-app}), $2\times 2$ random iterates ($T=1.024\times 10^7$), and the $17\times 17$ coupled relay ($4{,}456{,}448$ steps; max direct-logit discrepancy $1.01\times 10^{-17}$).

To reproduce \Cref{fig:algo-relay}(a), run \texttt{stress\_three.py} with \texttt{--fig3a} and an output filename. Reflected gradient projects $\bx_t+\eta(2F\bx_t-F\bx_{t-1})$ onto $W$ at each step. For OMWU we also evaluate the gap of the mean strategy over rounds $1$ through $t$. For restarted OMWU we retain the best individual gap across all epochs. The \texttt{--fig4} option generates the five points in \Cref{fig:scaling-app}.

For \Cref{fig:algo-relay}(b), \texttt{verify\_multitrace.py} records the maximizing block at every change. Only blocks 1 and 2 lead. They exchange the lead at $t=28{,}791$, $206{,}605$, $381{,}337$, $1{,}624{,}516$, $2{,}380{,}888$, and $4{,}244{,}082$. The proof clock assigns intervals to blocks independently of this ranking.

\clearpage
\section*{Impact Statement}
This paper presents theoretical work establishing convergence bounds for Optimistic Multiplicative Weights Update in two-player zero-sum matrix games. There are many potential societal consequences of machine learning and game-theoretic optimization, none of which we feel must be specifically highlighted here.

\section*{AI Disclosure Statement}
We used large language models for exploratory calculations, verification and plotting scripts, drafting, and proofreading. We reviewed the proofs and citations, checked algebraic identities with exact arithmetic, and compared trajectory prefixes with independent high-precision calculations. We take responsibility for all claims.

\bibliography{references}
\bibliographystyle{plainnat}

\newpage
\appendix

\section{Proof of \texorpdfstring{\Cref{thm:blocks}}{Theorem 2}: Multi-Block Dimensional Lower Bound}\label{app:blocks}

We first treat odd $d\ge 3$ (even $d\ge 6$ is handled in Section~\ref{app:blocks-const}). Write $A = -M$ where $M\in[-1,1]^{d\times d}$ is skew-symmetric ($M^\top = -M$). Because both players initialize at the uniform distribution and face opposite skew-symmetric payoffs, they share an identical single-distribution trajectory $p_t\in\DeltaSimp_d$ with duality gap $G_t = 2\max_{i\in[d]} (Mp_t)_i$. All hidden constants below are universal; an explicit rational verification of every constant appears in Section~\ref{app:blocks-const}.

\subsection{Block Structure and Unique Fully Mixed Equilibrium}

Recall the $3\times 3$ skew-symmetric core matrix $B$, its unique probability nullvector $\pi = \frac{1}{9}(1,4,4)^\top$ ($\ker B = \R\pi$) from \eqref{eq:core-B}, and the $7\times 7$ skew-symmetric relay block $D(\delta)$ from \eqref{eq:seven-block}, partitioned into three core actions $C$, one suppressor action $H$, and three observer actions $O$ (with $u=(1,1,1)^\top$ and $J=uu^\top$). The uncoupled block-diagonal matrix $M_0$ is the direct sum of:
\begin{enumerate}
  \item a $3$-action starter block $\delta_0 B$;
  \item $k = \lfloor (d-3)/7 \rfloor$ seven-action relay blocks $D(\delta_1), \dots, D(\delta_k)$; and
  \item $d - 3 - 7k$ single-action zero blocks (for odd $d\ge 3$, every block has odd size, so the total number of blocks $r$ is odd).
\end{enumerate}

\paragraph{Block nullspaces.}
For each $7$-action block $D(\delta)$, suppose $(x,h,y)^\top\in\ker D(\delta)$. The middle row gives $u^\top y = \delta u^\top x$. Left-multiplying the last three rows by $\pi^\top$ (using $\pi^\top B=0$ and $\pi^\top u = 1$) yields $h = \delta^2 u^\top x$. Substituting both into the first and last rows gives $\delta B x + c B y = 0$ and $c B x = 0$, hence $Bx = By = 0$ and therefore $(x,h,y) \propto (\pi, \delta^2, \delta\pi)$. Thus every block of $M_0$ has a one-dimensional strictly positive kernel.

\paragraph{Odd-cycle coupling and uniqueness.}
Let $W\in\{0,1\}^{d\times r}$ be the action-to-block indicator matrix, and let $K\in\{-1,0,1\}^{r\times r}$ be the directed $r$-cycle adjacency matrix minus its transpose ($K=0$ if $r=1$). Since $r$ is odd, $\ker K = \R\ones_r$ (entries at distance $2$ around an odd cycle must coincide). As in \eqref{eq:coupled-M}, set $M = M_0 + \beta W K W^\top$ with $\beta = 1/(dT^2)$. Left-multiplying $Mz=0$ by each block's normalized positive kernel vector annihilates $M_0$ and yields $K W^\top z = 0$, hence $W^\top z = \kappa\ones_r$ for some scalar $\kappa\in\R$, and each block slice equals $\kappa$ times that block's normalized positive kernel vector. Requiring $z$ to be a probability vector fixes $\kappa = 1/r$. Hence $\ker M$ is one-dimensional and strictly positive, normalizing to a unique fully mixed Nash equilibrium $p^*$ with game value $0$ (any minimax-optimal strategy must equalize all pure actions in the full support of an optimal opponent $p^*$, hence lie in $\ker M$). Since $WKW^\top$ vanishes on diagonal blocks, $|M_{ij}|\le 1$. For $c,\delta_j\le 1/10$, every row has $\ell_1$-norm at most $6$, so $\norm{M}_2 \le 6$ and $0<\eta\le 1/2048$ satisfies Assumption~1 of \citet{lazarsfeld2026when}.

\subsection{Shared-Denominator Trajectory Certificate}

Let $p_{t,b}$ be the slice of $p_t$ on block $b\in[r]$ with total mass $p_t(b)=\norm{p_{t,b}}_1$. Define scaled variables
\[
  q_t = d p_t, \qquad \gamma = \eta/d, \qquad \tau_t = (t-1)\gamma,
\]
with $q_0 = \ones_d$. Write $m_t = W^\top p_t$ and $f_t = K m_t$, so $\norm{f_t}_\infty\le 1$. Separating intra-block scores from inter-block drift, set $h_0=h_1=0$ (with $p_0 = \frac{1}{d}\ones_d$ uniform) and define for all $t\ge 1$:
\[
  h_{t+1} = h_t + \gamma M_0 q_t, \qquad
  g_{t,b} = \eta\beta\!\left(\sum_{s=1}^{t-1} f_{s,b} + f_{t-1,b}\right), \qquad
  \ell_{t,i} = h_{t,i} + \gamma (M_0 q_{t-1})_i \quad (i\in b).
\]
Then the exact global OMWU trajectory is given by
\[
  Z_t = \sum_{b=1}^r e^{g_{t,b}} \sum_{i\in b} e^{\ell_{t,i}},
  \qquad
  p_{t,i} = \frac{e^{\ell_{t,i}+g_{t,b}}}{Z_t},
\]
with $|g_{t,b}| \le \eta\beta t \le \eta$ for all $t\le T$. We prove by induction on $t\in\{0,1,\dots,T\}$ that with $K_0 = 1000$,
\begin{equation}\label{eq:shared-denom}
  K_0^{-1} e^{h_{t,i}} \;\le\; q_{t,i} \;\le\; K_0 e^{h_{t,i}},
  \qquad
  \sum_{i\in b} q_{t,i} \;\le\; K_0,
  \qquad
  h_{t,i} \;\le\; \log 14.
\end{equation}

\begin{proof}[Proof of \eqref{eq:shared-denom}]
Set $S_{b,t} = \sum_{i\in b} e^{h_{t,i}}$, $z_{b,t} = \mathrm{softmax}(h_{t,b})$, and $y_{b,t} = p_{t,b}/p_t(b) = \mathrm{softmax}(\ell_{t,b})$. Because each block's positive kernel is orthogonal to $h_{t,b}$, at least one entry satisfies $h_{t,i}\ge 0$, so $S_{b,t}\ge 1$. By skew-symmetry of $(M_0)_{bb}$, $y_{b,t}^\top (M_0 p_t)_b = 0$. Subtracting $\log S_{b,t}$ from $\log S_{b,t+1}$ and applying the softmax perturbation bound from \Cref{lem:energy} to the score difference $\eta (M_0)_{bb}(p_{t,b}-p_{t-1,b})$ gives
\[
  \log S_{b,t+1} - \log S_{b,t}
  \;=\; \KL(y_{b,t}\|z_{b,t+1}) - \KL(y_{b,t}\|z_{b,t})
  \;\le\; \frac{1}{2}\eta^2 \norm{p_{t,b}-p_{t-1,b}}_1^2.
\]
Inductively assume $S_{b,s}\le 14$ for all blocks $b$ and all $1\le s\le t$. Both $p_s$ and the global auxiliary iterate $r_s = \mathrm{softmax}(\eta\sum_{j=1}^{s-1} M p_j)$ have scores within $2\eta$ of $h_s$ coordinate-wise. Hence both global normalizers lie in $[r e^{-2\eta},\, 14 r e^{2\eta}]$, and every block carries mass at most $14 e^{4\eta}/r \le 56/r$ (which also holds for $p_0$). For any two global distributions $p,z$, Cauchy--Schwarz and $-\log v \ge 1-v$ (at $v=\sqrt{z_i/p_i}$) yield
\[
  \norm{p_b - z_b}_1^2
  \;\le\; 2\big(p(b)+z(b)\big)\sum_{i\in b}\big(\sqrt{p_i}-\sqrt{z_i}\big)^2
  \;\le\; 2\big(p(b)+z(b)\big)\KL(p\|z).
\]
Inserting $r_{s,b}$ between $p_{s,b}$ and $p_{s-1,b}$ and summing via the single-distribution version of \Cref{lem:energy} ($\sum_{s\ge 1}(\KL(p_s\|r_s)+\KL(p_{s-1}\|r_s))\le 2\log d$ for $\eta\le 1/4$) gives
\[
  \sum_{s=1}^t \norm{p_{s,b}-p_{s-1,b}}_1^2
  \;\le\; \frac{448}{r}\sum_{s=1}^t \Big[\KL(p_s\|r_s) + \KL(p_{s-1}\|r_s)\Big]
  \;\le\; \frac{896\log d}{r}.
\]
Hence $\log(S_{b,t+1}/S_{b,1}) \le 448\eta^2 (\log d)/r < \log 2$ (using $\eta\le 1/2048$ and $d\le 8r$, so $(\log d)/r \le \log 8$). Since $S_{b,1}\le 7$ on starter and $7$-action blocks (and $S_{b,s}$ equals block size $\le 8$ identically on zero-padding blocks), $S_{b,t+1}\le 14$ holds for all blocks, closing the induction. Returning to $Z_t$ with $1\le d/r\le 8$ gives $\frac{e^{-4\eta}}{14} \le \frac{d p_{t,i}}{e^{h_{t,i}}} \le 8 e^{4\eta}$ and $d p_t(b)\le 56 d/r$, proving \eqref{eq:shared-denom}.
\end{proof}

\subsection{Sustained Deviation Inside a Seven-Action Relay Block}

Fix a single $7$-action block with scale $\delta$, suppressing the block index. Write $Q_C = u^\top q_C$, $Q_O = u^\top q_O$, $I_t f = \gamma\sum_{s=1}^{t-1} f_s$, and discrete difference quotient $h' = (h_{t+1}-h_t)/\gamma$. By \eqref{eq:seven-block},
\begin{equation}\label{eq:block-ode}
  h'_C = \delta B q_C + \delta q_H u + c B q_O - \delta^2 Q_O u,\qquad
  h'_H = -\delta Q_C + Q_O,\qquad
  h'_O = c B q_C + \delta^2 Q_C u - q_H u.
\end{equation}

\paragraph{1. Early observer suppression.}
Set $a_0 = 1/K_0$ and $a_1 = q_* = 1/3000 < e^{-1}/K_0$. For $\tau_t \le a_0/\delta$, $h_H \ge -\delta K_0\tau_t \ge -1$, so $q_H \ge e^{-1}/K_0 > a_1$. Choosing $(c+\delta^2)K_0 \le a_1/2$ gives $h'_{O,i}\le -a_1/2$ and $h_{O,i}\le -a_1\tau_t/2$, whence $I_t Q_O$ over this initial phase is bounded by an absolute geometric-series constant $J_0$ (below we fix $J_1 = 2\cdot 10^7$ and $J_0 = J_1 - 1$), and $I_t q_H \ge a_0 a_1/\delta$ once $\tau_t > a_0/\delta$.

\paragraph{2. Preventing premature observer recovery.}
Eliminating $B q_C$ between $h'_C$ and $h'_O$ in \eqref{eq:block-ode} yields the exact discrete identity
\[
  h_O \;=\; \frac{c}{\delta} h_C - (1+c) I_t q_H u - \frac{c^2}{\delta} B I_t q_O + c\delta I_t Q_O u + \delta^2 I_t Q_C u.
\]
Set $J_1 = J_0 + 1$. On $a_0/\delta < \tau_t \le 1/\delta^2$, as long as $I_t Q_O \le J_1$, \eqref{eq:shared-denom} gives
\[
  h_{O,i} \;\le\; \frac{c\log 14 + c^2 J_1 - a_0 a_1}{\delta} + c\delta J_1 + K_0 \;\le\; -\frac{a_0 a_1}{2\delta},
\]
provided first $c\log 14 + c^2 J_1 \le a_0 a_1/4$ and then $\delta$ is sufficiently small. The additional observer mass accumulated over $a_0/\delta < \tau_t \le 1/\delta^2$ is at most $3K_0(\delta^{-2}+1)\exp(-a_0a_1/(2\delta)) < 1$, so by a first-crossing contradiction $I_t Q_O \le J_1$ holds throughout $\tau_t \le 1/\delta^2$.

\paragraph{3. Core oscillation persistence.}
Let $z_t = \mathrm{softmax}(h_{t,C})$, $v_t = q_{t,C}/Q_{C,t}$, and $V_t = \KL(\pi\|z_t)$, with $V_1 = \KL(\pi\|u/3) =: V_* > 0$. Since constant shifts within $C$ vanish upon normalization, the $2$-Lipschitz property of softmax ($\ell_\infty\to\ell_1$) gives $\norm{v_t-z_t}_1 \le 2\gamma(\delta K_0 + c Q_{O,t-1})$. Because $V$ is convex in logits with gradient $z_t-\pi$, and $\pi^\top B = 0$, $v_t^\top B v_t = 0$, \eqref{eq:block-ode} yields
\[
  V_{t+1}-V_t \;\ge\; -\gamma\big(\delta K_0\norm{z_t-v_t}_1 + 2c Q_{O,t}\big).
\]
Summing up to $\tau_t \le \alpha/\delta^2$ (accounting for the initial term $3\gamma$ in the shifted $Q_O$ sum) gives
\[
  V_t \;\ge\; V_* - 2\gamma K_0^2 \delta^2 \tau_t - 2c\big(J_1 + \gamma\delta K_0(J_1+3)\big).
\]
(For the starter block $\delta_0 B$, dropping all $c,Q_O,H$ terms yields $V_t \ge V_* - 2\gamma K_0^2\delta_0^2\tau_t$.) Selecting small universal constants $c>0$, $\alpha\in(0,1]$ with $2K_0^2\alpha + 4c(J_1+3) \le V_*/2$ and $\delta K_0\le 1$ keeps $V_t \ge V_*/2$ on $\tau_t \le \alpha/\delta^2$, forcing $\norm{v_t-\pi}_1$ strictly bounded away from $0$ and hence $\max_{i\in C}(Bv_t)_i \ge \rho > 0$ (since $Bv\le 0$ and $\pi^\top Bv = 0$ imply $Bv=0$). Moreover, $\pi^\top h_C = \delta I_t q_H - \delta^2 I_t Q_O \ge -1$, so $Q_C \ge e^{-1}/K_0 > q_*$.

\paragraph{4. Profitable observer deviation.}
On $\tau_t \le \alpha/\delta^2$, $h_H \le -\delta q_* \tau_t + J_1$. Hence there is a universal constant $D_0\ge 1$ such that whenever $\tau_t \in [D_0/\delta,\, \alpha/\delta^2]$, $q_H \le c q_*\rho/2$, and by \eqref{eq:block-ode},
\[
  \max_{i\in O} (M_0 q_t)_i \;\ge\; c q_*\rho/2.
\]
On the starter block, $\max_{i\in C}(M_0 q_t)_i \ge \delta_0 q_*\rho$ holds for all $\tau_t \in [0,\, \alpha/\delta_0^2]$.

\subsection{Covering the Full Horizon, Even Dimensions, and Explicit Constants}\label{app:blocks-const}

Set $A_0 = D_0/\alpha$ and chain $\delta_j = A_0 \delta_{j-1}^2$ so that $D_0/\delta_j = \alpha/\delta_{j-1}^2$. For $S = \eta T/d \ge \alpha A_0^2$, define
\[
  \delta_0 \;=\; A_0^{-1}\!\left(\frac{\alpha A_0^2}{S}\right)^{2^{-(k+1)}},
  \qquad
  \delta_j \;=\; A_0^{-1}\!\left(\frac{\alpha A_0^2}{S}\right)^{2^{j-k-1}} \in (0, 1/A_0],
\]
so that $\alpha/\delta_k^2 = S$. The real intervals $[\ell_j, u_j]$ with $\ell_0=0$, $\ell_j = D_0/\delta_j$ ($j\ge 1$), and $u_j = \alpha/\delta_j^2$ satisfy $\ell_j = u_{j-1}$ and cover $[0,S]$. Every integer iterate $1\le t\le T$ has $\tau_t = (t-1)\gamma \in [0,S)$, hence falls into at least one active stage on the shared clock $\gamma=\eta/d$. Returning to the coupled game $M = M_0 + \beta W K W^\top$,
\begin{align*}
  G_t &\;=\; 2\max_i\left(\frac{(M_0 q_t)_i}{d} + \beta (W f_t)_i\right)
       \;\ge\; \frac{2q_*\rho}{d}\min\!\left\{\delta_0, \frac{c}{2}\right\} - 2\beta \\
      &\;\ge\; \frac{2q_*\rho\min\{A_0^{-1}, c/2\} - 2S^{-3/2}}{d}\,S^{-2^{-(k+1)}},
\end{align*}
using $S\ge 1$, $T\ge S$, and $2^{-(k+1)}\le 1/2$.

\paragraph{Even dimensions ($d\ge 6$).}
Take $k=\lfloor(d-5)/7\rfloor$ and split the remaining $l=d-3-7k\ge 2$ actions into one or two padding blocks of size $s\le 8$ so that the total number of blocks $r$ is odd. Add the symmetric matrix $I_s - \frac{1}{s}\ones_s\ones_s^\top$ to each padding block. Although $M$ is no longer skew-symmetric, starting from uniform distributions keeps both players identically uniform inside every padding block, so the added symmetric term and its transpose vanish identically along the entire trajectory. Each padding block has one-dimensional left and right kernels spanned by $\ones_s$, preserving uniqueness of the fully mixed equilibrium and $d\le 8r$, leaving all bounds intact.

\paragraph{Explicit non-circular constants.}
To verify non-circularity, \texttt{verify\_constants.py} checks in exact rational arithmetic that
\begin{align*}
  K_0=1000,\quad a_0=10^{-3},\quad a_1=q_*=\tfrac{1}{3000},\quad J_1=2\cdot 10^7,\\
  c=10^{-10},\quad \alpha=10^{-9},\quad \rho=10^{-4},\quad D_0=10^{12}
\end{align*}
with $A_0=10^{21}$, horizon threshold $S_0=10^{33}$ (i.e., $\eta T/d \ge S_0$), and $c_*=10^{-29}$ satisfy all inequalities above with strict margin on every strict inequality ($\delta_j\le 10^{-21}$, achieving equality at $S=S_0$; $V_*\ge 8/81$ by Pinsker, and $V_t \ge V_* - 0.011$; if $\norm{z_t-\pi}_1 \le 0.01$, then $\min_i z_{t,i}\ge 1/9-0.01 > 0.1$ and $\log x \le x-1$ yields $\KL(\pi\|z_t) \le \sum_i (\pi_i - z_{t,i})^2/z_{t,i} \le 0.001 < 8/81 - 0.011$, a contradiction, so $\norm{z_t-\pi}_1 > 0.01$ and $\norm{v_t-\pi}_1 > 0.009$; finally $\norm{Bw}_2\ge \norm{w}_2$ for $u^\top w=0$ yields $\max_i (Bv_t)_i > 0.003/8 > \rho$). This completes the proof of \Cref{thm:blocks}. \hfill$\square$

\section{Proof of \texorpdfstring{\Cref{thm:upper}}{Theorem 3}: Fixed-Dimension Upper Bound}\label{app:upper}

Let $m,n\ge 1$ and $D=m+n$. Set $k = \lceil 8D^2\log_2(2D)\rceil$ and $K = 2k$. As in \Cref{sec:prelim-energy}, boldface $\bx_t = (p_t,q_t)\in W$ denotes the joint strategy profile and $\bX_k = \sum_{t=1}^k \bx_t$ its prefix sum. Throughout this appendix, $C$ may vary from line to line but always satisfies $C \le (D/\eta)^{O(1)}$ with universal hidden constants. All logarithms are natural unless written $\log_2$; $\norm{\cdot}_2$ denotes the Euclidean vector norm or matrix spectral norm, and $\norm{\cdot}_{\mathrm{F}}$ denotes the Frobenius norm.

By \Cref{lem:energy}, with $C_0 := \max(1,\lceil \log(mn)/\eta\rceil)$ from \Cref{sec:upper}, every $k\ge 1$ and $z\in W$ satisfy
\begin{equation}\label{eq:app-energy}
\begin{aligned}
  \sum_{t\ge 1}(a_t+b_t) &\le 2\log(mn), &
  \sum_{t\ge 1}\norm{\bx_t-\bx_{t-1}}_2^2 &\le 8\log(mn), \\
  G(\bX_k/k) &\le \frac{C_0}{k}, &
  \Psi_{k+1}(z) &\le \log(mn)+\eta k G(z).
\end{aligned}
\end{equation}
Moreover, $|G(\bx)-G(\bx')|\le \norm{\bx-\bx'}_1$ and $\norm{Fu}_\infty \le \norm{u}_1$. By the minimax theorem for finite zero-sum games there exists a point with $G=0$, so every sublevel set $\{z\in W: G(z)\le \delta\}$ ($\delta\ge 0$) is nonempty, and compactness of $W$ together with continuity of $G$ ensures that it is compact.

\subsection{Clean Scales and Coordinate Control}

Recall $\lambda_i(\delta) := \max\{z_i : z\in W,\, G(z)\le \delta\}$, $P_S$, $H_S := P_S F_{SS} P_S$, and the notion of a clean scale $[R,L]$ from \Cref{def:clean-scale}. For the trajectory sums in this appendix, fix a clean scale with $R\ge 10D$ an even integer and $L=R^{20}$. Let $S = \{i\in[D]: \lambda_i(C_0/L)\ge 1/R\}$ (nonempty for both players since any Nash equilibrium has a coordinate $\ge 1/D$ on each side), $O = S^c$, $P = P_S$, and $H = H_S$. Vectors on $S$ are embedded into $\R^D$ by zero-padding on $O$.

\begin{lemma}[Outside mass and inside log-probabilities]\label{lem:app-outside}
Let $o_t = \norm{\bx_{t,O}}_1$. Then
\begin{equation}\label{eq:app-outside}
  \sum_{t=1}^L o_t \;\le\; 2DR,
  \qquad
  -\log r_{k+1,i} \;\le\; 3\eta C_0 D R \qquad (i\in S,\ 0\le k\le L).
\end{equation}
Furthermore, there exists $z^*\in W$ such that $G(z^*)\le C_0/L$, $z_i^*\ge 1/(DR)$ for all $i\in S$, and $\norm{z^*_O}_1 \le 2DR/L$.
\end{lemma}

\begin{proof}
Since $G(\bX_L/L)\le C_0/L$, each $j\in O$ has $(\bX_L/L)_j \le 2R/L$; summing over $O$ and multiplying by $L$ gives $\sum_{t=1}^L o_t \le 2DR$. Averaging one maximizer of $\lambda_i(C_0/L)$ over all $i\in S$ produces $z^*$ by convexity of $G$, with $z_i^*\ge 1/(|S|R)\ge 1/(DR)$ and $\norm{z^*_O}_1\le 2DR/L$. Writing $\Ent(z^*)=-\sum_j z_j^*\log z_j^*\le \log(mn)$ for the sum of the two players' Shannon entropies, \eqref{eq:app-energy} yields
\[
  -z_i^*\log r_{k+1,i} \;\le\; -\sum_j z_j^*\log r_{k+1,j} \;=\; \KL(z^*\|r_{k+1}) + \Ent(z^*) \;\le\; 2\log(mn) + \eta k C_0/L \;\le\; 3\eta C_0
\]
for $1\le k\le L$ (and trivially at $k=0$). Dividing by $z_i^*\ge 1/(DR)$ proves \eqref{eq:app-outside}.
\end{proof}

Let $\mathcal{T}$ be the linear map that redistributes each player's mass on $O$ uniformly onto that player's $S$. Define $b = \mathcal{T}z^*$, $y_t = \mathcal{T}\bx_t$, and $Y_k = \sum_{t\le k} y_t$. For any $\bx\in W$ with outside mass $o$, $\norm{\mathcal{T}\bx - \bx}_1 = 2o$, $\norm{F(\mathcal{T}\bx-\bx)}_\infty \le 2o$, and centering on $S$ perturbs entries by at most $4o$.

\begin{lemma}[Centered payoffs]\label{lem:app-centered}
For every $0\le k\le L$,
\[
  \norm{P F_{SS} b}_\infty \le \frac{(C_0+8)DR}{L},\quad
  \norm{P F_{SS} Y_k}_\infty \le (3C_0+8)DR,\quad
  (F\bX_k)_j - (F\bX_k)_i \le 3C_0 DR
\]
for every $i\in S$ and every $j$ belonging to the same player as $i$.
\end{lemma}

\begin{proof}
Let $\mu_i$ be the maximum payoff of $i$'s player against $z^*$. Since $(z^*)^\top F z^*=0$, $G(z^*) = \sum_i z_i^*(\mu_i - (Fz^*)_i)$ is a sum of nonnegative terms, so $\mu_i - (Fz^*)_i \le C_0 DR/L$ for $i\in S$. Adding the redistribution error $4\norm{z^*_O}_1\le 8DR/L$ proves the first bound. Next, by \eqref{eq:omwu-dual} and \eqref{eq:app-outside}, $(F\bX_k)_j - (F\bX_k)_i = (\log r_{k+1,j}-\log r_{k+1,i})/\eta \le 3C_0 DR$. When $i,j\in S$, swapping $i$ and $j$ bounds the two-sided spread; adding $4\sum_{t\le k}o_t \le 8DR$ gives the second bound.
\end{proof}

\subsection{Moving Comparator and Clean-Scale Best-Iterate Guarantee}

Let $Q$ be the orthogonal projection onto the subspace of $\operatorname{im}P$ spanned by right singular vectors of $H$ with singular values $\le 1/L$ ($P=Q=0$ if $\operatorname{im}P=\{0\}$). Define
\[
  v_t = b + Q(y_t - b), \qquad e_t = y_t - v_t, \qquad B_k = \sum_{t\le k} v_t, \qquad U_k = Y_k - B_k = \sum_{t\le k} e_t.
\]
Note that $v_t$ sums to $1$ on each player's $S$ but may have negative entries.

\begin{lemma}[Prefix error and summation by parts]\label{lem:app-sbp}
Set $U_{\max} := (4C_0+16)D^2 R^2$. Then for all $0\le k\le L$ and $1\le N\le L$,
\begin{equation}\label{eq:app-sbp}
  \norm{U_k}_2 \le U_{\max}, \qquad
  \sum_{t=1}^N \norm{e_t}_2^2 \le C R^2 \sqrt{N}, \qquad
  \sum_{t=1}^N \norm{e_t}_2 \le C R N^{3/4}.
\end{equation}
\end{lemma}

\begin{proof}
Since $Y_k - kb \in \operatorname{im}P$ and every singular value of $H$ on $\operatorname{im}(P-Q)$ is at least $1/R$, \Cref{lem:app-centered} yields
\[
  \norm{U_k}_2 = \norm{(P-Q)(Y_k-kb)}_2 \le R\norm{H(Y_k-kb)}_2
  \le R\sqrt{D}\big(\norm{PF_{SS}Y_k}_\infty + k\norm{PF_{SS}b}_\infty\big) \le U_{\max}.
\]
Because $\mathcal{T}$ is column-stochastic, $\norm{\mathcal{T}w}_2\le \sqrt{D}\norm{w}_2$, hence by \eqref{eq:app-energy} we have $\sum_{t<L}\norm{e_{t+1}-e_t}_2^2 \le D\sum_{t<L}\norm{\bx_{t+1}-\bx_t}_2^2 \le 8D\log(mn)$. Using $\norm{e_N}_2\le 2\sqrt{2}$ and summation by parts,
\[
  \sum_{t=1}^N \norm{e_t}_2^2
  = U_N^\top e_N + \sum_{t=1}^{N-1} U_t^\top(e_t-e_{t+1})
  \le U_{\max}\!\left(2\sqrt{2} + \sqrt{N-1}\Big(\sum_{t<N}\norm{e_t-e_{t+1}}_2^2\Big)^{1/2}\right)
  \le C R^2 \sqrt{N},
\]
and Cauchy--Schwarz yields $\sum_{t=1}^N \norm{e_t}_2 \le C R N^{3/4}$.
\end{proof}

\begin{lemma}[Legal moving comparator]\label{lem:app-comp}
Set $C_1 := D + (4C_0+16)D^3$ and $M := DR(1+U_{\max}) \le C_1 R^3$. For $0\le k\le L$, define $n_k = M+k$ and $z_k = (Mb + B_k)/n_k$. Then $z_k\in W$, $z_{k,i}\ge 1/n_k$ for all $i\in S$,
\[
  \norm{P F_{SS} z_k}_2 \;\le\; \frac{(C_0+8)D^{3/2}R + 3}{L} \;\le\; \frac{CR}{L},
  \qquad\text{and}\qquad
  \norm{n_k z_k - \bX_k}_1 \;\le\; 7M.
\]
\end{lemma}

\begin{proof}
Since $b_i\ge 1/(DR)$, $Y_k\ge 0$, and $B_k=Y_k-U_k$, $(Mb+B_k)_i \ge 1 + U_{\max} - \norm{U_k}_2 \ge 1$ for $i\in S$, while player-wise sums equal $M+k$ and entries on $O$ vanish. Next, $z_k - b = Q(Y_k - kb)/n_k \in \operatorname{im}Q$ with $\norm{z_k-b}_2 \le 2\sqrt{2}<3$, so
\[
  \norm{PF_{SS}z_k}_2 \le \norm{PF_{SS}b}_2 + \norm{HQ(z_k-b)}_2 \le \sqrt{D}\norm{PF_{SS}b}_\infty + \frac{3}{L}.
\]
Finally, $n_k z_k - \bX_k = Mb - U_k + (Y_k-\bX_k)$ gives $\norm{n_k z_k - \bX_k}_1 \le 2M + \sqrt{D}U_{\max} + 4DR \le 7M$.
\end{proof}

\begin{lemma}[One-step moving-comparator bounds]\label{lem:app-step}
For every $1\le t\le L$,
\begin{align}
  -n_t z_t^\top F \bx_t &\;\le\; C n_t R/L + C M o_t, \label{eq:app-step1}\\
  n_t\Psi_t(z_t) - n_{t-1}\Psi_t(z_{t-1}) &\;\le\; -\KL(y_t\|z_t) + a_t + b_t + C R(o_t + \norm{e_t}_2). \label{eq:app-step2}
\end{align}
\end{lemma}

\begin{proof}
By skew-symmetry, $-n_t z_t^\top F \bx_t = (\bx_t-z_t)^\top F(n_t z_t)$. Subtracting each player's mean of $F(n_t z_t)$ over $S$ forms a vector $c_t$ without changing the inner product. On $S$, \Cref{lem:app-comp} gives $\norm{c_{t,S}}_\infty \le C n_t R/L$. For $j\in O$ and same-player $i\in S$, \Cref{lem:app-centered,lem:app-comp} give $(F(n_t z_t))_j - (F(n_t z_t))_i \le (F\bX_t)_j - (F\bX_t)_i + 2\norm{n_t z_t - \bX_t}_1 \le CM$, so averaging over $i\in S$ yields $c_{t,j}\le CM$. Since $\bx_{t,j}-z_{t,j}=\bx_{t,j}\ge 0$ on $O$ and $\norm{\bx_t-z_t}_1\le 4$, \eqref{eq:app-step1} follows.

For \eqref{eq:app-step2}, substitute $n_t z_t - n_{t-1} z_{t-1} = v_t = y_t - e_t$ (all supported on $S$). Dropping the non-positive term $-n_{t-1}\KL(z_{t-1}\|z_t)\le 0$ gives
\[
  n_t\Psi_t(z_t) - n_{t-1}\Psi_t(z_{t-1})
  \;\le\; \KL(y_t\|r_t) - \KL(y_t\|z_t) - \sum_{i\in S} e_{t,i}\log(z_{t,i}/r_{t,i}) + b_t.
\]
On $S$, $z_{t,i}\ge 1/n_t$ and \eqref{eq:app-outside} give $|\log(z_{t,i}/r_{t,i})| \le \log n_t + 3\eta C_0 DR \le C R$, hence
\[
  \Bigl|\sum_{i\in S} e_{t,i}\log(z_{t,i}/r_{t,i})\Bigr| \;\le\; CR\norm{e_t}_2.
\]
To compare $\KL(y_t\|r_t)$ with $a_t=\KL(\bx_t\|r_t)$ without touching $\log \bx_{t,i}$ near $0$, observe that $|\log(\bx_{t,i}/r_{t,i})|\le 2\eta$, so removing $O$ changes the KL divergence by at most $2\eta o_t$. For $i\in S$, the map $u\mapsto u\log(u/r_{t,i})$ on $(0,1]$ has derivative at most $1 - \log r_{t,i} \le 1 + 3\eta C_0 DR$. Increasing $\bx_{t,S}$ to $y_{t,S}$ adds total mass $o_t$, so the one-sided mean-value theorem gives
\[
  \KL(y_t\|r_t)\;\le\; a_t + (2\eta + 1 + 3\eta C_0 DR)o_t,
\]
proving \eqref{eq:app-step2}.
\end{proof}

\begin{lemma}[Clean-scale best iterate]\label{lem:app-clean}
If $R\ge \max(10D, C_1+2)$ and $[R,R^{20}]$ is clean, then $\min_{1\le t\le R^{20}} G(\bx_t) \le C/R$.
\end{lemma}

\begin{proof}
Multiply \eqref{eq:energy-step} at $z=z_t$ by $n_t$, add \eqref{eq:app-step2}, use \eqref{eq:app-step1}, and telescope over $t=1,\dots,N$ for $N := R^{16} \in [M, L]$ (using $M\le C_1 R^3\le R^4\le N$ and $\sum_{t\le N} n_t\le 2N^2$):
\begin{align*}
  \sum_{t=1}^N \KL(y_t\|z_t)
  &\;\le\; M\log(mn) + \sum_{t=1}^N (a_t+b_t) + C\!\left(\frac{2N^2 R}{L} + (M+R)\sum_{t=1}^N o_t + R\sum_{t=1}^N \norm{e_t}_2\right) \\
  &\;\le\; C\big(MR + N^2 R/L + R^2 N^{3/4}\big) \;\le\; \frac{CN}{R^2},
\end{align*}
since $MR\le C_1 R^4$, $N^2 R/L = R^{13}$, and $R^2 N^{3/4} = R^{14} = N/R^2$. For $N/2 < t \le N$, $\norm{z_t - \bX_t/t}_1 \le (\norm{n_t z_t - \bX_t}_1 + 2M)/t \le 9M/t$, so $G(z_t) \le C_0/t + 9M/t \le CM/N$. Averaging over $N/2 < t \le N$ via $|G(\bx_t)-G(z_t)|\le 2o_t + 2\sqrt{\KL(y_t\|z_t)}$ and Cauchy--Schwarz gives
\[
  \frac{2}{N}\sum_{N/2 < t \le N} G(\bx_t)
  \;\le\; \frac{CM}{N} + \frac{8DR}{N} + 2\sqrt{\frac{2}{N}\sum_{t=1}^N \KL(y_t\|z_t)}
  \;\le\; \frac{C}{R}. \qedhere
\]
\end{proof}

\subsection{Algebraic Certificates for Bad Scales and Polynomial Pigeonhole}

Treat the $mn$ entries of $A$ and $C_0$ as $s = mn+1 \le D^2$ formal variables. We show that every bad scale $[R,L]$ produces a nonzero rational function $f(A,C_0)$ from a single finite integer-polynomial family $\mathcal{F}$ satisfying
\begin{equation}\label{eq:cert-band}
  \frac{1}{DL} \;\le\; |f(A,C_0)| \;\le\; \frac{D}{R}.
\end{equation}

\begin{lemma}[Coordinate-condition certificates]\label{lem:app-lp}
There is a finite family $\mathcal{F}_{\mathrm{LP}}$ (depending only on $m,n$) of rational functions in $(A,C_0)$ whose integer numerator and denominator polynomials have total degree $\le 2D+1$ and coefficient $\ell_1$-norm $\le 2(D+1)(D!)^2$, such that whenever Condition~1 of \Cref{def:clean-scale} fails on $[R,L]$, some $f\in\mathcal{F}_{\mathrm{LP}}$ is defined at $(A,C_0)$ and satisfies $f(A,C_0)\in[1/L,1/R]$.
\end{lemma}

\begin{proof}
For each $i$, $g_i(v) := \lambda_i(C_0 v)$ maximizes $z_i$ subject to $\ones^\top z_p=\ones^\top z_q=1$, $-z_j\le 0$, and $w^\top F z \le C_0 v$ ($mn$ pure pairs $w$). Choosing a maximizer of maximal active-constraint rank guarantees $D$ linearly independent active constraints (otherwise moving along a null direction of the active constraints keeps the linear objective constant until hitting a new constraint, contradicting maximal rank). For each $D$-row candidate basis $B$ with matrix $U_B$ and right-hand side $u_B + v u'_B$, Cramer's rule gives $z_j^B(v) = (a_{B,j} + v b_{B,j})/c_B$ where $c_B = \det U_B$ depends only on $A$, and $a_{B,j},b_{B,j},c_B$ are integer polynomials of degree $\le D$ and coefficient $\ell_1$-norm $\le D!$.

Include in $\mathcal{F}_{\mathrm{LP}}$ all roots $-J_0/J_1$ of every basis-feasibility linear form $J_{B,u}(v)=J_0+v J_1$ (degree $\le D+1$), all roots $-K_0/K_1$ of every two-basis objective difference $K_{B,B',i}(v)=K_0+v K_1$ (degree $\le 2D$), and all intercepts $a_{B,i}/c_B$ (skipping identically zero denominators). If no defined value of $\mathcal{F}_{\mathrm{LP}}$ lies in $[1/L, 1/R]$, then basis feasibility and objective ordering are invariant across $[1/L, 1/R]$, so $g_i(v) = a' + b'v$ on $[1/L, 1/R]$ with $a'\notin[1/L,1/R]$. Because $g_i$ is nondecreasing, takes values in $[0,1]$, and is \emph{concave} on $[0,\infty)$ (convex combinations of optimal strategies for $v_1,v_2$ are feasible for the convex combination), evaluating concavity between $0$, $u=1/L$, and $w=1/R$ yields $(1-u/w)a' \ge (1-u/w)g_i(0)\ge 0$, so $a'\ge 0$, $b'\ge 0$, and $a'+b'/R\le 1 \implies b'\le R$. Thus $a'>1/R \implies g_i(1/L)>1/R$, while $a'<1/L \implies g_i(1/L)=a'+b'/L \le (1+R)/L \le 2R/L$, so Condition~1 holds.
\end{proof}

\begin{lemma}[Singular-value certificates]\label{lem:app-sv}
There is a finite family $\mathcal{F}_{\mathrm{sv}}$ (depending only on $m,n$) of rational functions in $A$ whose integer numerator and denominator polynomials have total degree $\le D$ and coefficient $\ell_1$-norm $\le D^4 D! D^{6D}$, such that whenever Condition~2 of \Cref{def:clean-scale} fails on $[R,L]$, some $f\in\mathcal{F}_{\mathrm{sv}}$ is defined at $A$ and satisfies \eqref{eq:cert-band}.
\end{lemma}

\begin{proof}
Fix $S$ and write $H=H_S$ of order $a=|S|\le D$ with singular values $\sigma_1\ge\dots\ge\sigma_a$. Let $D_0=1$ and let $D_j$ be the maximum absolute $j\times j$ minor of $H$. We prove $\sigma_j/D \le D_j/D_{j-1} \le j\sigma_j$ whenever $\sigma_j>0$:
\begin{itemize}
  \item \emph{Upper side:} Pick a $j\times j$ submatrix $V$ with $|\det V|=D_j$. By Cramer's rule, $|(V^{-1})_{\ell r}|\le D_{j-1}/D_j$, so $\norm{V^{-1}}_2 \le \norm{V^{-1}}_{\mathrm{F}} \le j D_{j-1}/D_j$, whence $D_j/(jD_{j-1}) \le \sigma_{\min}(V) \le \sigma_j(H)$ (restricting the rank-$(j-1)$ truncated SVD of $H$ to $V$ preserves rank $\le j-1$ and does not increase spectral norm).
  \item \emph{Lower side:} For $j=1$, $\sigma_1\le\norm{H}_{\mathrm{F}}\le D D_1$. For $j\ge 2$, pick $U=H_{I,J}$ with $|\det U|=D_{j-1}$ and set $B = H_{:,J} U^{-1} H_{I,:}$ (rank $\le j-1$). Then $(H-B)_{\ell r}=0$ if $\ell\in I$ or $r\in J$, while otherwise Schur-complement elimination gives $\det\begin{pmatrix} U & H_{I,r} \\ H_{\ell,J} & H_{\ell r} \end{pmatrix} = (\det U)(H-B)_{\ell r}$, so $|(H-B)_{\ell r}|\le D_j/D_{j-1}$ and $\sigma_j \le \norm{H-B}_{\mathrm{F}} \le D D_j/D_{j-1}$.
\end{itemize}
Clearing denominators via $\Delta := (|S_p||S_q|)^2 \le D^4$ makes $\widetilde{H}:=\Delta H$ have integer linear forms in $A$ with coefficient $\ell_1$-norm $\le D^6$. Collecting all ratios $f = \det \widetilde{H}_{I',J'}/(\Delta\det\widetilde{H}_{I,J})$ ($|I'|=|J'|=j$, $|I|=|J|=j-1$, skipping identically zero denominators) yields a defined certificate with $|f(A)| = D_j/D_{j-1}\in(1/(DL),\, D/R)$ whenever $\sigma_j\in(1/L, 1/R)$, with degree $\le D$ and coefficient $\ell_1$-norm $\le D^4 D! D^{6D}$.
\end{proof}

\begin{lemma}[Existence of a clean scale]\label{lem:app-pigeonhole}
Set $\mathcal{F} = \mathcal{F}_{\mathrm{LP}}\cup\mathcal{F}_{\mathrm{sv}}$, so every $f=p/q\in\mathcal{F}$ has integer polynomials of degree $\le 3D$ and coefficient $\ell_1$-norm $\le H_0 := (10D)^{20D}$. For every even integer $R_0\ge 10D$, defining $R_{j+1}=R_j^{20}$, at least one $[R_j, R_{j+1}]$ ($0\le j < K = 2k$) is clean.
\end{lemma}

\begin{proof}
Suppose for contradiction that all $K$ scales are bad. For $i=1,\dots,k$, pick a certificate $f_i = p_i/q_i\in\mathcal{F}$ from the even-indexed bad scale $[R_{2i-2}, R_{2i-1}]$ and set $\rho_i = |f_i(A,C_0)| > 0$. By \eqref{eq:cert-band}, $\rho_1 \le D/R_0 \le 1/10 < 1/4$, and for every $1\le i < k$ with $S := R_{2i-1} \ge 10D$ (separated by a full skipped scale from $R_{2i}=S^{20}$),
\[
  \rho_i \ge \frac{1}{DS},
  \qquad
  \rho_{i+1} \le \frac{D}{S^{20}} = \frac{D^4}{S^{17}}\left(\frac{1}{DS}\right)^3 \le \rho_i^3.
\]
We claim that for any distinct subsets $I,J\subseteq[k]$, the smaller of $\prod_{i\in I}\rho_i$ and $\prod_{i\in J}\rho_i$ is strictly less than $1/4$ of the larger. Indeed, let $j = \max(I\triangle J)$ and assume $j\in I\setminus J$. Canceling common factors and using $\rho_i < 1$,
\[
  \frac{\prod_{i\in I}\rho_i}{\prod_{i\in J}\rho_i} \;\le\; \frac{\rho_j}{\prod_{i<j}\rho_i}.
\]
If $j=1$, the right-hand side is $\rho_1 < 1/4$. If $j\ge 2$, backward iteration of $\rho_{\ell+1}\le\rho_\ell^3$ gives $\rho_i \ge \rho_j^{3^{-(j-i)}}$, so $\prod_{i<j}\rho_i \ge \rho_j^{\sum_{r=1}^{j-1} 3^{-r}} \ge \rho_j^{1/2}$, and $\rho_j \le \rho_1^3 < 1/64$, whence $\rho_j/\prod_{i<j}\rho_i \le \rho_j^{1/2} < 1/8 < 1/4$.

Now form the $N_0 = 2^k$ formal integer polynomials $P_I = \prod_{i\in I} p_i \prod_{i\notin I} q_i$ ($I\subseteq[k]$). Each $P_I$ has degree $\le 3kD$ and coefficient $\ell_1$-norm $\le H_0^k$, using at most $N_1 = (1+3kD)^{D^2}$ monomials in the $s\le D^2$ formal variables. Summing $P_I$ over any subfamily $\mathcal{U}\subseteq 2^{[k]}$ ($2^{N_0}$ choices) yields integer coefficient vectors in $[-N_0 H_0^k,\, N_0 H_0^k]^{N_1}$ (at most $(2N_0 H_0^k + 1)^{N_1}$ distinct vectors). For all $D\ge 2$, $\log_2(2D)\le D$, $\log_2(10D)\le 3D$, and $k=\lceil 8D^2\log_2(2D)\rceil \le 9D^3$, giving
\begin{align*}
  N_1 &\le (2D)^{5D^2},\qquad
  \frac{N_0}{N_1} \ge (2D)^{3D^2} \ge (2D)^{12}, \\
  \log_2(2N_0 H_0^k + 1) &\le 2 + k + 20Dk\log_2(10D) \le 551 D^5 < 4096 D^{12} = (2D)^{12}.
\end{align*}
Thus $(2N_0 H_0^k + 1)^{N_1} < 2^{N_0}$. By the pigeonhole principle, there exist distinct $\mathcal{U},\mathcal{V}\subseteq 2^{[k]}$ with the formal identity $\sum_{I\in\mathcal{U}} P_I = \sum_{I\in\mathcal{V}} P_I$. Canceling common indices and evaluating at $(A,C_0)$ yields $\sum_{I\in\mathcal{U}\triangle\mathcal{V}} \epsilon_I P_I(A,C_0) = 0$ ($\epsilon_I\in\{\pm 1\}$), where $|P_I(A,C_0)| = (\prod_i |q_i(A,C_0)|)\prod_{i\in I}\rho_i > 0$. Ordering the nonzero summands by magnitude $|z_1|\ge |z_2|\ge\dots\ge |z_\ell|$ gives $|z_{a+1}| < |z_a|/4$, so $|\sum_{a=1}^\ell z_a| \ge |z_1|(1-\sum_{r\ge 1} 4^{-r}) = \frac{2}{3}|z_1| > 0$, a contradiction.
\end{proof}

\begin{proof}[Proof of \Cref{thm:upper}]
Set $U := T^{20^{-K}}$, $R_0 := 2\lfloor U/2\rfloor$, and $R_* := \max(10D, C_1+2) = (D/\eta)^{O(1)}$. If $R_0\ge R_*$, then $R_K = R_0^{20^K}\le T$ and $U < 2R_0$. \Cref{lem:app-pigeonhole} provides a clean scale $[R_j, R_{j+1}]$ with $R_0\le R_j < R_{j+1}\le T$, and \Cref{lem:app-clean} gives $\min_{1\le t\le T} G(\bx_t) \le \min_{1\le t\le R_{j+1}} G(\bx_t) \le C/R_j \le 2C/U$. If $R_0 < R_*$, then $G(\bx_1)\le 2 \le 2(R_*+2)/U$. Since no dynamical constant is iterated across the $K$ scales, the final prefactor remains $(D/\eta)^{O(1)}$.
\end{proof}

\section{Proof of \texorpdfstring{\Cref{prop:barrier}}{Proposition 1}: Quadratic Scale Barrier}\label{app:barrier}

Let $r\ge 1$, $C_0\ge 1$, $R_0\ge 64 r C_0$, set $K := r^2$, and define $R_{k+1}=R_k^{20}$ for $0\le k < K$. We construct a $(2r+1)\times(2r+1)$ game (total dimension $D=4r+2$) with unique interior Nash equilibrium on which \emph{every} scale $[R_k, R_{k+1}]$ ($0\le k < r^2$) fails Condition~1 of \Cref{def:clean-scale}.

Write row strategies as $p=(x,y,p_0)\in\DeltaSimp_{2r+1}$ with $x,y\in\R^r$ and a blank action $p_0$, and similarly for column strategies $q$. Index scales by $k(i,j) := (j-1)r + i - 1$ for $1\le i,j\le r$, and set
\[
  b_{ij} := R_{k(i,j)}^{-4}, \qquad
  h_j := R_{jr}^{-1}, \qquad
  \mu := R_K^{-2}.
\]
Define the $(2r)\times(2r)$ matrix $B$, the shifting operator $D_0$, and the game matrix $A$ by
\[
  B \;=\; \begin{pmatrix} I_r & 0 \\ -b^\top & \operatorname{diag}(h) \end{pmatrix},
  \qquad
  D_0 \;=\; [I_{2r}\ \ 0] - \mu\ones_{2r}\ones_{2r+1}^\top,
  \qquad
  A \;=\; \frac{1}{2} D_0^\top B D_0.
\]
Clearly $|A_{ab}|\le (1+2r\mu)^2/2 < 1$. The strictly positive strategies $p^* = q^* = (\mu\ones_{2r},\, 1-2r\mu)$ satisfy $D_0 p^* = D_0 q^* = 0$, hence value $0$ and $G(p^*,q^*)=0$. Any optimal row strategy $p$ must satisfy $p^\top A = 0$ (otherwise contradicting full support of $q^*$). Subtracting the blank column from each non-blank column gives $(D_0 p)^\top B = 0$; since $B$ is lower-triangular with positive diagonal, $D_0 p = 0$ and thus $p=p^*$ (and symmetrically $q=q^*$).

Fix any pair $(i,j)\in[r]^2$ and abbreviate $k=k(i,j)$, $R=R_k$, $L=R_{k+1}$, $\tau=C_0/L$, and $b_0=b_{ij}=R^{-4}$. Since $R\ge 64 r C_0$, both $\frac{1}{2}b_0$ and $2b_0$ lie strictly inside $(2R/L,\, 1/R)$. We prove $\frac{1}{2}b_0 \le \lambda_i(\tau) \le 2b_0$:
\begin{itemize}
  \item \emph{Feasible witness:} Set $q=q^*$ and obtain $p$ from $p^*$ by shifting mass $b_0/2$ from $p_0$ to $x_i$ and mass $1/2$ from $p_0$ to $y_j$. Then $w := B^\top D_0 p$ has first $r$ entries non-positive (with $w_i=0$) and last $r$ entries zero except $w_{r+j}=h_j/2$. Since $jr\ge k+1$ and $r\mu\le 1/L$,
  \[
    G(p,q^*) \;=\; \max_\ell (p^\top A)_\ell \;=\; \frac{1}{2}\big(\max\{0,\max_\ell w_\ell\} - \mu\ones^\top w\big) \;\le\; \frac{h_j + r\mu}{4} \;\le\; \tau.
  \]
  Hence $\lambda_i(\tau) \ge p_i = \mu + b_0/2 > b_0/2$.
  \item \emph{Upper bound on all feasible points:} Suppose $G(p,q)\le \tau$. Since the game value is $0$, every column payoff $(p^\top A)_\ell \le \tau$. Their $q^*$-weighted average is $0$ and the blank column carries weight $1-2r\mu \ge 1/2$, so the blank column payoff is at least $-\tau$. Subtracting it from each non-blank column yields $B^\top D_0 p \le 4\tau\ones_{2r}$. Using $\mu\le\tau$ and $0<h_\ell\le 1$,
  \[
    x_i \;\le\; 5\tau + \sum_{\ell=1}^r b_{i\ell} y_\ell,
    \qquad
    h_\ell y_\ell \;\le\; 5\tau \quad (1\le \ell\le r).
  \]
  For $\ell < j$, $h_\ell^{-1} = R_{\ell r} \le R$, so $y_\ell \le 5\tau R$. For $\ell \ge j$, $b_{i\ell} \le b_0$ and $\sum_\ell y_\ell \le 1$. Combining both gives $x_i \le b_0 + 5\tau(1+rR) \le 2b_0$.
\end{itemize}
As $(i,j)$ ranges over $[r]^2$, every consecutive scale $[R_k,R_{k+1}]$ ($0\le k < r^2$) fails Condition~1 of \Cref{def:clean-scale}. \hfill$\square$

\section{Proof of \texorpdfstring{\Cref{prop:random}}{Proposition 2}: Tight \texorpdfstring{$2\times 2$}{2x2} Random-Iterate Bound}\label{app:random}

Fix $\eps = 0.01$ and $0 < \eta \le 1/2$. For all sufficiently large $T$, set $\delta = 20/(\eta T) \le 0.001$ and write $x,y\in[0,1]$ for the first-action probabilities of the row and column players. The row player maximizes $U(x,y) = (x-\delta)(\eps-y)$, corresponding to the equivalent loss matrix $A = (1-\delta)\eps - U \in [0,1]^{2\times 2}$ with $\norm{A}_2\le 2$ and unique interior Nash equilibrium $(\delta,\eps)$. This loss already lies in the range of \citet{cai2025separation}, so no rescaling is needed. Our lower bound uses $0<\eta\le 1/2$, and $\eta\le 1/512$ also satisfies Assumption~1 of \citet{lazarsfeld2026when}.

Let $\tau_t = (t-1)\eta$, $s_t = \eta\sum_{j=1}^{t-1}(\eps - y_j)$, and $w_t = \eta\sum_{j=1}^{t-1}(x_j - \delta)$. Under repeated uniform initialization \cite{lazarsfeld2026when}, the actual binary logits are $s_t + \eta(\eps-y_{t-1})$ and $w_t + \eta(x_{t-1}-\delta)$ for all $t\ge 1$. Under zero-prediction OFTRL initialization \cite{cai2026separation}, the prediction term is omitted at $t=1$ (so $x_1=y_1=1/2$). Both conventions obey the following three bounds (verified in exact rational arithmetic by \texttt{verify\_random.py}):
\begin{enumerate}
  \item \emph{Early pit formation ($\tau_t \le 1/\delta$):} Since $x_j\ge 0$, $w_t \ge -\delta\tau_t \ge -1$, so $y_t \ge \sigma(-1-\eta\delta) > 0.265$. Hence $\eps - y_j < -0.255$, which forces $s_t \le -0.255\tau_t$ and a non-positive row prediction term, giving $x_t \le \sigma(-0.255\tau_t) \le e^{-0.255\tau_t}$.
  \item \emph{Pit persistence ($1/\delta < \tau_t \le 20/\delta$):} Having accumulated at least $1/(\eta\delta)$ early steps of loss $\le -0.255\eta$,
  \[
    s_t \;\le\; -\frac{0.255}{\delta} + 0.01\tau_t \;\le\; -\frac{0.055}{\delta}.
  \]
  Summing the geometric bound on $\tau_t\le 1/\delta$ and the exponential bound on $1/\delta < \tau_t \le 20/\delta$ yields, for all $0<\delta\le 0.001$,
  \[
    \eta\sum_{j=1}^T x_j \;\le\; \eta + \frac{1}{0.255} + \frac{20}{\delta}\exp\!\left(0.005 - \frac{0.055}{\delta}\right) \;\le\; 4.5.
  \]
  \item \emph{Persistent final-third exploitability ($\tau_t \ge 11/\delta$, which holds whenever $\lceil 2T/3 \rceil \le t \le T$):} We have $w_t \le 4.5 - \delta\tau_t \le -6.5$, so $y_t \le \exp(-6.5+\eta) < 0.0025$. Deviating on the row side to pure action~$1$ against $y_t$ (while comparing to equilibrium value $0$ of $U$) yields
  \[
    G(x_t,y_t) \;\ge\; (1-\delta)(\eps - y_t) \;>\; 0.999\times 0.0075 \;>\; 0.007.
  \]
\end{enumerate}
Since at least the final third of all iterates satisfy $G(x_t,y_t)>0.007$, the uniform random-iterate duality gap obeys $\frac{1}{T}\sum_{t=1}^T G(x_t,y_t) > 0.002 = \Theta(1)$. \hfill$\square$

\section{Closing Lemmas: \texorpdfstring{$p_2=1/2$}{p\_2=1/2}, Dimensional Lifting, Zero Initial Prediction, and High-Dimensional Random Iterates}\label{app:extensions}

\begin{figure}[ht]
  \centering
  \includegraphics[width=0.78\textwidth]{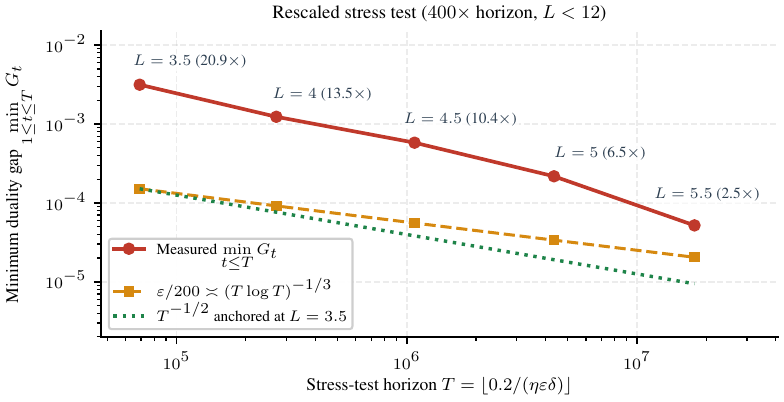}
  \caption{\textbf{Rescaled $3\times 3$ stress test.} We set $\eps=\exp(-L)$, $\delta=10L\eps^2$, and $\eta=3\times 10^{-3}$ for $L\in\{3.5,4,4.5,5,5.5\}$, below the threshold $L\ge 12$. We multiply the unrounded horizon in \eqref{eq:TL} by $400$ before taking the floor, giving $T=\lfloor 0.2/(\eta\eps\delta)\rfloor$ and a maximum of $17{,}758{,}447$ steps. The measured minimum gap $\min_{t\le T} G_t$ remains above the reference curve $\eps/200$ ($20.9\times$ down to $2.5\times$), while the ratio of $\eps/200$ to the $T^{-1/2}$ slope guide (anchored to $\eps/200$ at $L=3.5$) grows from $1.00\times$ to $2.17\times$.}
  \label{fig:scaling-app}
\end{figure}

This appendix supplies four concise proofs built on \Cref{sec:prelim-energy} and the main theorems, closing all boundary dimension cases, initialization remarks, and high-dimensional random-iterate bounds referenced in \Cref{tab:separation}, \eqref{eq:phase}, and \Cref{thm:blocks}, together with the finite-horizon scaling stress test (\Cref{fig:scaling-app}).

\begin{lemma}[Matching $2\times 2$ lower and all-matrix upper bounds: $p_2^{\mathrm{int}} = p_2^{\mathrm{all}} = 1/2$]\label{lem:p2-lower}
Fix $0 < \eta \le 1/2048$. For every integer $T\ge 1$, there exists an admissible $2\times 2$ game $A_T \in [-1,1]^{2\times 2}$ with a unique fully mixed Nash equilibrium such that $\min_{1\le t\le T} G(x_t,y_t) > T^{-1/2}/200$. Together with the interior upper bound of \citet{lazarsfeld2026when} (Theorem~5.2) and the pure-saddle upper bound proved below, this gives $p_2^{\mathrm{int}} = p_2^{\mathrm{all}} = 1/2$.
\end{lemma}

\begin{proof}
\emph{Lower bound (unique fully mixed equilibrium).}
Set $a = 1/10$, $\lambda = T^{-1/2}$, and $U_T(x,y) = \lambda(x_1 - a)(y_1 - a)$ on $\DeltaSimp_2\times\DeltaSimp_2$, with $A_T = -U_T$. The unique Nash equilibrium is $x^* = y^* = (a, 1-a)$, and the rank-one matrix $A_T$ satisfies $\norm{A_T}_2 = \lambda(a^2 + (1-a)^2) = 0.82\lambda \le 0.82$, so $\eta \le 1/2048$ satisfies Assumption~1 of \cite{lazarsfeld2026when}. Write $X_t = x_{t,1} - a \in [-0.1, 0.9]$, $Y_t = y_{t,1} - a \in [-0.1, 0.9]$, and $H_t = \DBer(a\|x_{t,1}) + \DBer(a\|y_{t,1})$. Repeating Step~4 of \Cref{thm:three} without any third-action terms, the logit increments satisfy $|\Delta u_t| = \eta\lambda |2Y_t - Y_{t-1}| \le 1.9\eta\lambda < 2\eta\lambda$ (and similarly $|\Delta v_t| < 2\eta\lambda$, including at $t=0$ where $Y_0=Y_{-1}=0.4$). Since the logistic map $\sigma$ is $\frac{1}{4}$-Lipschitz, $|X_t-X_{t-1}|, |Y_t-Y_{t-1}| \le \frac{1}{2}\eta\lambda$. Convexity of $\DBer(a\|\sigma(\cdot))$ and first-order cancellation give
\[
  H_{t+1} - H_t \;\ge\; \eta\lambda\big[X_t(Y_t-Y_{t-1}) - Y_t(X_t-X_{t-1})\big] \;\ge\; -2\eta^2\lambda^2
\]
for all $t\ge 0$. Summing over $0\le t < T$ gives $H_t \ge 2\DBer(0.1\|0.5) - 2\eta^2\lambda^2 T > 0.7$ for all $1\le t\le T$. By the same $\ell_1$-comparison as in \Cref{thm:three}, $|X_t|+|Y_t| > 0.05$ and hence $G(x_t,y_t) \ge a\lambda(|X_t|+|Y_t|) > \lambda/200$ for all $1\le t\le T$.

\medskip\noindent\emph{Upper bound for all $2\times 2$ games.}
Fix $0<\eta\le 1/2048$ and any $A\in[-1,1]^{2\times 2}$. Every $2\times 2$ game with an interior Nash equilibrium is covered by \citet{lazarsfeld2026when} (Theorem~5.2), since $\norm{A}_2\le 2$ and $\eta\le 1/2048 < (216\cdot 2 + 36)^{-1}$. Every remaining $2\times 2$ game admits a pure saddle point: indeed, if each player's two pure actions tied at some interior mixture of the opponent, the pair of mixtures would form a fully mixed Nash equilibrium; otherwise one player's affine payoff difference has constant sign on $(0,1)$, hence weakly the same sign at both endpoints, and pairing that player's weakly dominant pure action with a pure best response yields a pure saddle.

Relabel this pure saddle as $(2,2)$ and write
\[
  A - A_{22}\ones\ones^\top \;=\; \begin{pmatrix} c & b \\ -a & 0 \end{pmatrix},
  \qquad a,b\ge 0, \qquad h := c + a - b.
\]
We may assume $h\ge 0$, since replacing $A$ by $-A^\top$ swaps the players and flips the sign of $h$ while preserving both the OMWU trajectory (up to player swap) and the duality gap; all entrywise bounds and \Cref{lem:energy} below are applied to the original bounded matrix $A$ (or $-A^\top$). Let $x_t = p_{t,1}$, $y_t = q_{t,1}$, $r_t = h x_t - a$, $f(x) = b x + (h x - a)_+$, and $\ell(u) = \log(u/(1-u))$. The row and column payoff differences are $b + h y_t \ge 0$ and $r_t$, respectively, so $G(p_t,q_t) = f(x_t) + a y_t$ with $f$ nondecreasing. By \eqref{eq:omwu},
\[
  \ell(x_{t+1}) - \ell(x_t) \;=\; -\eta\big[b + h(2y_t - y_{t-1})\big],
  \qquad
  \ell(y_{t+1}) - \ell(y_t) \;=\; \eta(2r_t - r_{t-1}).
\]
Each coordinate of $A^\top(2p_t-p_{t-1})$ for the bounded matrix $A\in[-1,1]^{2\times 2}$ lies in $[-3,3]$, so normalizing the exponential update gives $y_t/y_{t-1}\ge e^{-6\eta}\ge 1/2$ for all $t\ge 1$. Since $y_{-1}=y_0$, it follows that $2y_t - y_{t-1} \ge 0$ for all $t\ge 0$, whence both $x_t$ and $r_t$ are nonincreasing from $t=0$.

Let $\bar p_k, \bar q_k, \bar x_k, \bar y_k$ denote averages over $1,\dots,k$. Because $r_t$ is nonincreasing, the positive terms among $r_1,\dots,r_T$ form a prefix of length $k\in\{0,\dots,T\}$. If $k>0$, the prefix bound in \eqref{eq:energy-sum} gives
\[
  \eta\sum_{j=1}^T (r_j)_+ \;=\; \eta k(h\bar x_k - a)
  \;\le\; \eta k f(\bar x_k) \;\le\; \eta k G(\bar p_k, \bar q_k) \;\le\; \log 4,
\]
and for $k=0$ the sum vanishes. Since $r_t$ is nonincreasing, $2r_j - r_{j-1} \le r_j$ for every $j\ge 1$; summing over $j=t,\dots,T-1$ yields $\ell(y_T)-\ell(y_t) \le \eta\sum_{j=1}^T (r_j)_+ \le \log 4$ for every $1\le t\le T$, so $y_T \le 4y_t/(1+3y_t) \le 4y_t$. Averaging over $1\le t\le T$ gives $y_T \le 4\bar y_T$, while monotonicity gives $x_T \le \bar x_T$. Applying \eqref{eq:energy-sum} once more yields the last-iterate bound
\[
  \min_{1\le t\le T} G(p_t,q_t) \;\le\; G(p_T,q_T) \;\le\; f(\bar x_T) + 4a\bar y_T \;\le\; 4 G(\bar p_T,\bar q_T) \;\le\; \frac{4\log 4}{\eta T}.
\]
Combining the interior and pure-saddle cases gives $B_{2,2}^{\mathrm{all}}(T;\eta) = O_\eta(\sqrt{\log T/T})$ for all $T\ge 2$, allowing every exponent $p<1/2$, while the fully mixed lower bound above excludes every $p>1/2$ for both classes. Hence $p_2^{\mathrm{int}} = p_2^{\mathrm{all}} = 1/2$.
\end{proof}

\begin{lemma}[Lifting \Cref{thm:three} to every fixed $d\ge 3$]\label{lem:lift-three}
For every fixed integer $d\ge 3$ and every constant $0<\eta\le 1/2048$, there exist admissible $d\times d$ games $\widehat{A}_T \in [-1,1]^{d\times d}$ with a unique fully mixed Nash equilibrium such that $\min_{1\le t\le T} G_{\widehat{A}_T}(\hat x_t,\hat y_t) = \Omega_{d,\eta}((T\log T)^{-1/3})$ for all sufficiently large $T$. In particular, $p_d^{\mathrm{int}} \le 1/3$ for every $d\ge 3$ (including $d=4$).
\end{lemma}

\begin{proof}
Let $s = d - 2 \ge 1$, let $C \in \{0,1\}^{3\times d}$ aggregate the first $s$ coordinates into action~$1$ while preserving the last two coordinates, and let $P = I_d - C^\top (CC^\top)^{-1} C$ be the orthogonal projection onto $\ker C$. Given the $3\times 3$ loss matrix $A$ from \eqref{eq:three-game} with parameter $L \ge 20 + 6\log d$, set
\[
  \widehat{A} \;=\; \frac{C^\top A C + P/2}{2d}, \qquad \gamma \;=\; \frac{\eta}{2d}.
\]
Because $\norm{C}_2 = \sqrt{s}$ and $\norm{A}_2\le 1+6\eps$, $\norm{\widehat{A}}_2 \le (s(1+6\eps)+1/2)/(2d) < 1$ and $|\widehat{A}_{ij}| \le 1$, so $\eta\le 1/2048$ satisfies Assumption~1. Splitting the equilibrium $(x^*,y^*)$ of $A$ uniformly across the $s$ copies of action~$1$ yields a fully mixed Nash equilibrium $(\hat x^*, \hat y^*)$ of $\widehat{A}$ with value $0$. For any minimax-optimal column strategy $\hat y$ of the game, indifference against the full-support optimal row strategy $\hat x^*$ forces $\widehat{A}\hat y = 0$; applying $P$ annihilates $C^\top A C$ and yields $P\hat y = 0$, so $\hat y$ is constant on the first $s$ coordinates and its aggregate $C\hat y$ must equal $y^*$, proving uniqueness (and symmetrically for $\hat x^*$).

By symmetry, uniform initialization preserves equal probabilities across the first $s$ actions at every step, so $P\hat x_t = P\hat y_t = 0$ identically; thus the aggregate profiles $x_t = C\hat x_t$, $y_t = C\hat y_t$ follow the exact $3\times 3$ OMWU update on $A$ at step size $\gamma$ starting from $x_{-1}=x_0=y_{-1}=y_0=(s,1,1)/d$, with global duality gap $G_{\widehat{A}}(\hat x_t,\hat y_t) = G_A(x_t,y_t)/(2d)$.

In \eqref{eq:log-rec}, add initial log-ratios $u_0=v_0=\log s$ and $s_0=w_0=0$, set $t_0 = \lceil 64 d L/\gamma \rceil$, and replace $\eta$ by $\gamma$ in $t_M = \lfloor 1/(\gamma\delta)\rfloor$ and $t_1 = \lceil 4L/(\gamma\delta)\rceil$. For any $L\ge 20 + 6\log d$, we have $d\eps < 0.02$, and on $0\le t\le t_0$ we have $|u_t-u_0|, |v_t-v_0| \le (64dL+2\gamma)\eps < 0.005$ and $w_t \ge -\gamma\delta t_0 - \gamma > -0.002$, whence $y_{t,3} \ge 0.97/d$, $r_{s,t}\le -0.95/d$, $s_t \le -0.95\gamma t/d + \gamma$, $x_{t,1} > 0.32$, and $x_{t_0,1} > 0.497$. Summing the geometric decay of $x_{j,3}$ gives
\[
  \gamma\sum_{j=0}^{t_0-1} x_{j,3}
  \;\le\; \frac{e^\gamma}{1 + s e^{-0.005}}\!\left(\gamma + \frac{d}{0.95}\right) \;<\; 1.63.
\]
Applying \Cref{lem:energy} on the full $d\times d$ game and data-processing (grouping) bounds $\KL(y^*\|y_t) \le 2\log d + 4\eta$, giving $y_{t,2} \ge d^{-5}$ and $y_{t,3} \ge c_d := e^{-1.01} d^{-5} > \eps$ through $t_M$. Moreover, $L \ge 20 + 6\log d$ ensures
\[
  \frac{L\eps}{c_d} \;\le\; \frac{(20+6\log d)e^{-18.99}}{d} \;<\; 10^{-7},
\]
so setting $T_L = \lfloor c_d/(4\gamma\eps\delta)\rfloor$ guarantees $t_0 < t_M < t_1 < T_L$, gives $s_t \le -19L$ on $[t_0-2, t_M]$, and for $t_M\le t\le T_L$ yields $s_t \le -3c_d/(4\delta) + (1+c_d)\gamma \le -19L$. Since $\gamma T_L \eps^{18} \le c_d\eps^{15}/(40L) = o(1)$, Steps~3--4 and the fixed-step-size rate inversion of Step~5 of \Cref{thm:three} carry over with these substitutions (using $H_{t_0} > 0.35$ and $w_{t_0} < 1.67$), giving $G_{\widehat{A}}(\hat x_t,\hat y_t) \ge \eps/(400d)$ for all $1\le t\le T_L$.
\end{proof}

\begin{lemma}[Extending \Cref{thm:upper} to zero initial prediction]\label{lem:upper-cai}
Under the zero-prediction OFTRL initialization of \citet{cai2026separation} ($\bx_1 = u$, $h_1=0$, $h_2=\eta F u$, $\bx_2 = \Soft(2\eta F u)$), \Cref{thm:upper} continues to hold with the identical exponent $20^{-K}$ and $(D/\eta)^{O(1)}$ prefactor.
\end{lemma}

\begin{proof}
Set $\bx_0 = u$ for bookkeeping, so $a_1 = b_1 = 0$. The softmax perturbation bound from \Cref{lem:energy} gives $b_2 = \KL(u\|\Soft(\eta F u)) \le \eta^2$. Since $u^\top F u = 0$, direct calculation yields $E_2 - E_1 = 2b_2$ and $\Psi_2(z) - \Psi_1(z) = -\eta z^\top F u + 2b_2$, while for all $t\ge 2$ the step inequality \eqref{eq:energy-step} holds unchanged. Equivalently, replacing $\log(mn)$ by $\Lambda := \log(mn) + 2\eta^2$ in \eqref{eq:app-energy}, setting $C_0 = \max(1,\lceil \Lambda/\eta\rceil)$, using $8D\Lambda$ for the squared-increment sum in \Cref{lem:app-sbp}, and absorbing the single $t=1$ slack $2\eta^2(M+1) = O(M)$ into \Cref{lem:app-clean} leaves every clean-scale and algebraic-counting bound in \Cref{app:upper} intact.
\end{proof}

\begin{lemma}[High-dimensional random-iterate and last-iterate lower bound]\label{lem:random-high-d}
For every fixed integer $d\ge 2$, every constant $0<\eta\le 1/2048$, and all sufficiently large integers $T$ (specifically $T \ge \lceil 40000d/\eta\rceil$), there exist admissible $d\times d$ games $\widehat{A}_T \in [-1,1]^{d\times d}$ with a unique fully mixed Nash equilibrium such that, under both repeated-uniform and zero-prediction initializations, every iterate in the final third $\lceil 2T/3\rceil \le t \le T$ satisfies $G_{\widehat{A}_T}(\hat x_t,\hat y_t) > 0.007/(2d)$ (in particular $G_{\widehat{A}_T}(\hat x_T,\hat y_T) = \Omega_d(1)$), and
\[
  \frac{1}{T}\sum_{t=1}^T G_{\widehat{A}_T}(\hat x_t,\hat y_t) \;>\; \frac{0.002}{2d} \;=\; \Theta_d(1).
\]
\end{lemma}

\begin{proof}
Partition the $d$ actions into two groups of sizes $\lceil d/2\rceil$ and $\lfloor d/2\rfloor$, and form $\widehat{A} = (C^\top A C + P/2)/(2d)$ with $\gamma = \eta/(2d)$ as in \Cref{lem:lift-three}, where $A\in[0,1]^{2\times 2}$ is the two-action loss from \Cref{prop:random} with $\eps=0.01$ and $\delta = 20/(\gamma T) \le 0.001$ (guaranteed by $T \ge \lceil 40000d/\eta\rceil$). Here the game value of $\widehat{A}$ is $v/(2d)$ with $v = (1-\delta)\eps$, so any minimax-optimal column strategy $\hat y$ satisfies $\widehat{A}\hat y = (v/(2d))\ones_d$; since $P\ones_d = 0$, applying $P$ still yields $P\hat y = 0$ and equilibrium uniqueness (and symmetrically for $\hat x^*$). Exact aggregate dynamics at step size $\gamma$ and $G_{\widehat{A}}(\hat x_t,\hat y_t) = G_A(x_t,y_t)/(2d)$ follow identically to \Cref{lem:lift-three}, with aggregate initial log-ratios equal to $b := \log(\lceil d/2\rceil/\lfloor d/2\rfloor) \in [0,\log 2]$.

For $\tau_t = (t-1)\gamma \le 1/\delta$, the argument of \Cref{app:random} still gives $y_t > 0.265$ and hence $x_t \le \sigma(b - 0.255\tau_t)$. By monotonicity and integration,
\[
  \gamma \sum_{\tau_t \le 1/\delta} x_t
  \;\le\; \gamma + \int_0^\infty \sigma(b - 0.255u)\,du
  \;=\; \gamma + \frac{\log(1 + e^b)}{0.255} \;<\; 4.32.
\]
For $1/\delta < \tau_t \le 20/\delta$, $x_t \le e^b\exp(0.005 - 0.055/\delta) \le 2\exp(0.005 - 0.055/\delta)$, so the total scaled mass through $T$ remains below $4.5$. Whenever $\lceil 2T/3\rceil \le t \le T$, $\delta\tau_t \ge 40/3 - \gamma\delta$, so the column logit is at most $\log 2 + 4.5 - 40/3 + \gamma\delta + \gamma < -6$, giving $y_t < e^{-6} < 0.0025$ and aggregate gap $>0.007$. Dividing by $2d$ yields $G_{\widehat{A}}(\hat x_t,\hat y_t) > 0.007/(2d)$ for every $\lceil 2T/3\rceil \le t \le T$, and averaging over all $T$ rounds gives $\frac{1}{T}\sum_{t=1}^T G_{\widehat{A}}(\hat x_t,\hat y_t) > 0.002/(2d)$.
\end{proof}

\clearpage
\section{Proof of \texorpdfstring{\Cref{thm:three-upper}}{Theorem 4}: Three-Action Upper Bound}\label{app:three-upper}

We use the joint play $\bx_t$, prefix sum $\bX_k$, unpredicted anchor $r_t$ and potential $\Psi_t$ of \Cref{lem:energy}. Write $C,c>0$ for constants that may change from line to line and depend only on the dimensions and $\eta$. The symbols $\lesssim,\gtrsim$ absorb such constants. Unsubscripted norms are Euclidean. The estimates in the first two subsections hold in any fixed dimensions.

\subsection{Reference Actions, Gain Variance, and Cumulative Scores}

By \eqref{eq:energy-sum} and the entropy bound, for any comparator $w\in W$ and $k\ge0$,
\begin{equation}\label{eq:anchor-floor}
 w_i(-\log r_{k+1,i})\le \KL(w\|r_{k+1})+\Ent(w)
 \le 2\log(mn)+\eta kG(w).
\end{equation}
Choose any equilibrium $z^*$ and a reference action of largest equilibrium probability for each player. Their equilibrium probabilities are at least $1/\max(m,n)$. Taking $w=z^*$ gives a uniform positive floor for both reference anchors and hence for their plays, since played and anchor logs differ by at most $2\eta$. No floor is needed for any other equilibrium coordinate.

Let $i^\circ$ be the reference on the side of $i$. Define the gain relative to this reference and its cumulative score by
\[
 g_i(z)=(Fz)_i-(Fz)_{i^\circ},\quad
 s_i(k)=\sum_{t=1}^k g_i(\bx_t),\quad
 D_i(N)=1+\max_{0\le k\le N}(-s_i(k)).
\]
Thus $g_{i^\circ}=0$. Taking $w=\bX_N/N$ and $w=z^*$ in \eqref{eq:anchor-floor} gives
\begin{equation}\label{eq:depth}
 s_i(k)=\eta^{-1}\log\frac{r_{k+1,i}}{r_{k+1,i^\circ}}\le C,\qquad
 D_i(N)\big((\bX_N/N)_i+z_i^*\big)\le C .
\end{equation}
Indeed the average has $NG(w)\le C$ and the log ratio is bounded below by the log of its numerator.

A second consequence of the energy estimate is
\begin{equation}\label{eq:weighted}
 \sum_{t\ge1}\sum_i \bx_{t,i}g_i(\bx_t)^2\le C .
\end{equation}
To see this, put $u_i=\log(\bx_{t,i}/r_{t,i})$. Since $|u_i|\le2\eta$, Taylor's inequality gives
\[
 a_t=\sum_i\bx_{t,i}(e^{-u_i}-1+u_i)
 \ge \tfrac12 e^{-2\eta}\sum_i\bx_{t,i}u_i^2 .
\]
Subtracting $u_{i^\circ}$ from $u_i$ gives $\eta g_i(\bx_{t-1})$. The floor on $\bx_{t,i^\circ}$ bounds $u_{i^\circ}^2$ by $Ca_t$. This proves the weighted estimate for the predicted gains. The cost of replacing them by current gains is bounded using $(u+v)^2\le2u^2+2v^2$, Lipschitz continuity of each $g_i$ and the squared movement sum in \eqref{eq:energy-sum}.

\paragraph{Two frequent actions.}
Suppose along a sequence that $R\to\infty$, $N/R^3\to\infty$ and $G(\bx_t)\ge1/R$ for $1\le t\le N$. Call $g_i(\bx_t)\ge1/(4R)$ a hit. By skew symmetry,
\begin{equation}\label{eq:hit-gap}
 G(z)=\max_{i\text{ row}}g_i(z)+\max_{i\text{ column}}g_i(z)-\sum_i z_i g_i(z).
\end{equation}
Here the weighted sum has summable squares by \eqref{eq:weighted} and Cauchy--Schwarz. Outside $O(R^2)$ rounds its magnitude is below $1/(4R)$, so there is a hit. Select the two actions $i,j$ with most hits, in decreasing order and breaking ties arbitrarily. The first has at least $cN$ hits and hence total positive gain at least $c'N/R$. By \eqref{eq:depth} its total negative part is also $\gtrsim N/R$. Since gains have magnitude at most two, there are $\gtrsim N/R$ negative rounds, even after removing the exceptional rounds. Another action must hit on each such round. The hit fraction $f$ of $j$ therefore satisfies $c/R\le f\le1$.

Write bars for means over this prefix and suppress $\bx_t$ in gains. We claim
\begin{equation}\label{eq:hits}
\begin{aligned}
 \overline{g_i^+}&\gtrsim 1/R,&
 \overline{(g_i-\bar g_i)^2}&\gtrsim 1/(R^2 f),\\
 D_i(N)&\gtrsim \sqrt N/(R^2 f),&
 D_j(N)&\gtrsim f\sqrt N/R^2 .
\end{aligned}
\end{equation}
Indeed the set $E$ of negative rounds of $i$ has size $O(fN+R^2)=O(fN)$, since each other action has at most $fN$ hits. If $\bar g_i\ge-c_0/R$ for sufficiently small fixed $c_0$, then
$\sum_{t\in E}(\bar g_i-g_{i,t})\ge\sum_t g_{i,t}^- - c_0N/R\gtrsim N/R$.
Otherwise the hits alone contribute $\gtrsim N/R$ to the positive centered sum. The negative centered sum has the same magnitude and is supported on $E$. In either case Cauchy--Schwarz on $E$ gives the variance bound. For any action $l$, summation by parts gives
\begin{equation}\label{eq:hit-parts}
 \sum_{t=1}^N g_{l,t}^2=s_l(N)g_{l,N}
 +\sum_{t<N}s_l(t)(g_{l,t}-g_{l,t+1})\le C D_l(N)\sqrt N ,
\end{equation}
using \eqref{eq:depth}, Lipschitz continuity and \eqref{eq:energy-sum}. Apply this to the variance lower bound for $i$ and to the $fN$ hits for $j$. In particular, both depths are $\gtrsim\sqrt N/R^3$, and both mean probabilities are $O(R^2/(f\sqrt N))$.

\subsection{A Comparison on a Face}

Retain any set of actions containing both references. Let $J$ move the excluded mass of each player to that player's reference, and write
$y_t=J\bx_t$, $Y_t=\sum_{l=1}^t y_l$, $\widehat y_t=Y_t/t$.
Let $M_p,M_q$ be the respective total excluded masses through $N$. Suppose $|g_i(y)|\le d_0$ for every retained action on the entire retained face. Then
\begin{equation}\label{eq:face}
 \sum_{t=1}^N\KL(y_t\|\widehat y_t)
 \le C\big((1+M_p)(1+M_q)+N^3d_0^2\big).
\end{equation}

To prove this, expand the entropy terms using $t\widehat y_t=(t-1)\widehat y_{t-1}+y_t$. The supports of the means can only grow, and terms multiplied by zero at $t=1$ are omitted. This gives
\[
\begin{aligned}
 t\Psi_t(\widehat y_t)-(t-1)\Psi_t(\widehat y_{t-1})
 &=\KL(y_t\|r_t)-\KL(y_t\|\widehat y_t)\\
 &\quad -(t-1)\KL(\widehat y_{t-1}\|\widehat y_t)+b_t .
\end{aligned}
\]
The first divergence is at most $a_t+C\norm{\bx_t-y_t}_1$. Indeed each discarded log ratio is bounded by $2\eta$ and the derivative of $v\log(v/r_{t,i^\circ})$ is bounded above for $0<v\le1$. Add $t$ times \eqref{eq:energy-step} at $\widehat y_t$. Its linear term divided by $\eta$ equals
\[
 -Y_t^\top F\bx_t=(\bx_t-\widehat y_t)^\top F Y_t .
\]
Subtract the reference score in each block. Replacing retained coordinates of $\bx_t$ by those of $y_t$ changes only references, now with centered score zero. The retained contribution is bounded by
\[
 td_0\norm{y_t-\widehat y_t}_1
 \le 2td_0\sqrt{\KL(y_t\|\widehat y_t)}
 \le \tfrac12\KL(y_t\|\widehat y_t)+2t^2d_0^2.
\]
For an excluded row, its centered score against $\bX_t$ is $s_i(t)\le C$. Redistribution of column mass changes it by at most $4M_q$. Its coefficient is $\bx_{t,i}\ge0$. The analogous column bound is $C+4M_p$. Summing costs at most $C(M_p+M_q+M_pM_q)$. The potentials telescope to $N\Psi_{N+1}(\widehat y_N)\ge0$, and $\sum_t(a_t+b_t)\le C$. Absorbing the half divergence proves \eqref{eq:face}.

On the last half of the prefix, $G(\widehat y_t)\le C(1+M_p+M_q)/N$ by \eqref{eq:energy-sum} and Lipschitz continuity. The mean distance from $\bx_t$ to $y_t$ there is at most $4(M_p+M_q)/N$. Hence $(1+M_p)(1+M_q)=o(N/R^2)$ and $Nd_0=o(1/R)$ already contradict a persistent gap by \eqref{eq:face}, Pinsker and Cauchy--Schwarz.

We need a sharper comparison when $f$ is small. Expanding squares around the updated mean shows that appending $y_t$ increases the sum of squared deviations by $(t-1)\norm{y_t-\widehat y_{t-1}}^2/t$. Thus
\[
 \sum_{t=1}^N\norm{y_t-\widehat y_N}^2
 =\sum_{t=2}^N\frac{t}{t-1}\norm{y_t-\widehat y_t}^2
 \le 4\sum_{t=1}^N\KL(y_t\|\widehat y_t).
\]
For the first selected action let $e_t=g_i(\bx_t)-g_i(y_t)$. By affinity and Lipschitz continuity,
\[
 \sum_t(g_i(\bx_t)-\bar g_i)^2
 \le C\sum_t\norm{y_t-\widehat y_N}^2+2\sum_t e_t^2 .
\]
Comparing \eqref{eq:hits} with \eqref{eq:face} therefore gives a contradiction whenever
\begin{equation}\label{eq:face-criterion}
 (1+M_p)(1+M_q)=o\!\left(\frac{N}{R^2 f}\right),\quad
 Nd_0=o(1/R),\quad
 \sum_{t=1}^N e_t^2=o\!\left(\frac{N}{R^2 f}\right).
\end{equation}
For later use, if a fixed $w\in W$ satisfies $w^\top Fz\ge \sigma\sum_{i\in I}z_i-e$ for all $z\in W$, telescoping \eqref{eq:energy-step} and using $\Psi_1(w)\le\log(mn)$ gives
$\sigma\sum_{i\in I}(\bX_N)_i\le C+Ne$.

\subsection{Three Actions and the Exclusion of Pairs on Opposite Sides}

Assume \eqref{eq:three-upper} fails for fixed $0<\eta\le1/4$. Along a sequence with $g_{\min}=\min_{1\le t\le T}G(\bx_t)$ and $T^{1/28}g_{\min}\to\infty$, put
\[
 R=\max\{T^{1/56},1/g_{\min}\},\qquad
 \Lambda=\min\{R,(T/R^{28})^{1/20}\},\qquad U=R^{28}\Lambda^{20}.
\]
Since $g_{\min}\le2$, we have $T\to\infty$ and $T/R^{28}=\min\{\sqrt T,Tg_{\min}^{28}\}\to\infty$. Thus $R,\Lambda\to\infty$, $U\le T$ and the gap is at least $1/R$ throughout. Round time indices down. All asymptotic estimates are uniform along this sequence. We may pass to an infinite subsequence in any case that recurs. Recompute the selected actions and $f$ at each prefix. Swapping players replaces $A$ by $-A^\top$ and preserves the dynamics and gap up to the swap.

We first rule out a selected pair on opposite sides on any prefix with $N/R^{16}\to\infty$. After swapping if necessary, denote the probabilities of the first and second selected actions by $s$ (column) and $\xi$ (row). Denote the remaining nonreference probabilities by $x$ (row) and $y$ (column). Subtracting reference gains and eliminating the reference probabilities gives
\begin{equation}\label{eq:split}
\begin{aligned}
 u=g_x&=h+D y+B s, & u_\xi=g_\xi&=a+C_1 y+E s,\\
 v=g_y&=k-D x-C_1\xi, & v_s=g_s&=b-B x-E\xi .
\end{aligned}
\end{equation}
The interaction coefficients are four-entry differences of $-A$ on the row side. The column coefficients are their negative transpose. Each has magnitude at most four.

By \eqref{eq:depth} and \eqref{eq:hits}, $\bar\xi+\bar s=O(R^2/(f\sqrt N))=o(R^{-2})$.
Since $\bar v_s\le C/N$ and $\overline{v_s^+}\gtrsim1/R$, the mean absolute deviation of $v_s$ is $\gtrsim1/R$. In \eqref{eq:split} the centered $\xi$ term contributes at most $8\bar\xi$, while $\overline{|x-\bar x|}\le2\bar x$. Thus $|B|\bar x\gtrsim1/R$. The centered $\xi$ term has mean square $O(\bar\xi)=o(1/(R^2 f))$, so \eqref{eq:hits} also forces $\overline{(x-\bar x)^2}\gtrsim1/(R^2 f)$. Applying the absolute deviation argument to $u_\xi$ with $fN$ hits yields $|C_1|\bar y\gtrsim f/R$. Consequently \eqref{eq:depth} bounds all absolute prefix sums of $u,v$ through $N$ by $C|B|R,C|C_1|R/f$, respectively.

Multiply $v$ by $x-\bar x$ and sum. The constant vanishes and $\sum_t(x_t-\bar x)x_t=\sum_t(x_t-\bar x)^2$. Summation by parts against the prefix sums of $v$ costs $O((R/f)\sqrt N)$ by \eqref{eq:energy-sum}. The remaining cross term costs at most $4N\bar\xi$. It follows that
\[
 |D|\le \frac{CR^2 f}{N}\big((R/f)\sqrt N+N\bar\xi\big)
 \le CR^4/\sqrt N .
\]
Averaging $u$ gives $|h|\le C|B|R/N+|D|+4\bar s$, and averaging $v$ similarly gives $|k|\le C|C_1|R/(fN)+|D|+4\bar\xi$. Hence $|h|+|k|+|D|\le d_0:=CR^4/\sqrt N$.

Put $V=N/R^{16}$ and $J_0=\lfloor R^3 V^{1/4}\rfloor$. Then $J_0\le N$ and $RJ_0d_0=O(V^{-1/4})=o(1)$. Summing $u$ and $v$ over this shorter prefix gives
\[
 |B|\sum_{t\le J_0}s_t\le C|B|R+J_0d_0,\qquad
 |C_1|\sum_{t\le J_0}\xi_t\le C|C_1|R^2+J_0d_0 .
\]
Since $|B|\gtrsim R^{-1}$ and $|C_1|\gtrsim R^{-2}$, the two masses are $O(R)$ and $O(R^2)$.

Let $\sigma(l)=(1+e^{-l})^{-1}$. The exact conditional probability from \eqref{eq:omwu-dual} is
\[
 \frac{x_t}{1-\xi_t}
 =\sigma\left(\eta\sum_{1\le l<t}u_l+\eta u_{t-1}\right).
\]
The logit differs from $\eta B\sum_{1\le l<t}s_l$ by at most $C(J_0d_0+s_{t-1})$, including the prediction at $t=1$. Removing the conditioning costs at most $\xi_t$. Substitution in \eqref{eq:split}, and the analogous calculation on the other side, give
\[
\begin{aligned}
 \left|v_{s,t}-\left[b-B\sigma\left(\eta B\sum_{1\le l<t}s_l\right)\right]\right|
 &\le C(J_0d_0+s_{t-1}+\xi_t),\\
 \left|u_{\xi,t}-\left[a+C_1\sigma\left(-\eta C_1\sum_{1\le l<t}\xi_l\right)\right]\right|
 &\le C(J_0d_0+\xi_{t-1}+s_t).
\end{aligned}
\]
Both bracketed sequences are nonincreasing, since their derivatives in the cumulative masses are $-\eta B^2\sigma'$ and $-\eta C_1^2\sigma'$.

If all prefix sums of a sequence $g$ are at most $C$ and $v$ is nonincreasing, then $\sum g_t^+\le C+2\sum|g_t-v_t|$. Indeed the positive terms of $v$ form a prefix, so their sum is at most $C+\sum|g_t-v_t|$. Applying this twice bounds the selected positive gains by $O(1+R^2+J_0^2d_0)$. The positive parts of $u,v$ cost $O(J_0d_0+R^2)$ by \eqref{eq:split}. The weighted term in \eqref{eq:hit-gap} costs $O(\sqrt{J_0})$ by \eqref{eq:weighted}. Since $J_0/R^3\to\infty$ and $RJ_0d_0\to0$, each of these costs is $o(J_0/R)$, contradicting the gap lower bound.

\subsection{A Pair on One Side and the Small-Bias Case}

Use the three prefixes
\begin{equation}\label{eq:prefixes}
 N_1=R^8\Lambda^2,\qquad N_2=R^{37/2}\Lambda^6,\qquad U=R^{28}\Lambda^{20}.
\end{equation}
At $U$ the selected actions must be on one side, say the two nonreference columns. Write $y=(y_1,y_2)$ for their probabilities, and $x,\xi$ for the nonreference row probabilities. The relative gains have the form
\begin{equation}\label{eq:same}
 g_x=H-c^\top y,\quad g_\xi=A_0-d^\top y,\qquad
 v_i=b_i+c_i x+d_i\xi\quad(i=1,2),
\end{equation}
where $v_i$ is a column gain and $|c_i|,|d_i|\le4$. Here $d_i$ denotes a slope only in this proof. Put $\delta=R^3/\sqrt U$. At $U$, $\overline{\norm{y}_1}=O(\delta)$. The first selected gain has mean absolute deviation $\gtrsim1/R$, so one row probability, say $x$, has $\bar x\gtrsim1/R$. By \eqref{eq:depth} all its absolute prefix scores through $U$ are $O(R)$. Averaging \eqref{eq:same} at $U$ now gives
\begin{equation}\label{eq:bias}
 |H|\le C\delta,\qquad A_0\le C\delta,\qquad b_i+c_i\bar x+d_i\bar\xi\le C/U .
\end{equation}
For $\xi$ we have used only the upper score bound. The action with probability $x$ has a two-sided bound of order $R$. It cannot be selected at either $N_j$, since selection would require depth $\gtrsim\sqrt{N_j}/R^3$, whose ratio to $R$ diverges by \eqref{eq:hits}. At $N_2$ opposite sides are excluded as well, so both columns are selected.

Set $a_*=R^{-9}\Lambda^{-3}$. Suppose first that $A_0\ge-a_*$. At $N_1$, if $\xi$ is selected, the other action must be a column $i$. Their hit fractions satisfy $f_\xi f_i\gtrsim1/R$. By \eqref{eq:depth} and \eqref{eq:hit-parts},
\[
 \bar y_i\le CR^2/(f_i\sqrt{N_1})=o(f_\xi/R),
\]
since the ratio is at most $CR^4/\sqrt{N_1}=O(1/\Lambda)$. With $j\ne i$ write $g_\xi=-d_j y_j+e_t$. The mean absolute error from $e_t=A_0-d_i y_{t,i}$ is $o(f_\xi/R)$ by \eqref{eq:bias} and the lower bound on $A_0$. The main term has a fixed sign. If nonpositive, the positive part of $g_\xi$ has mean $o(f_\xi/R)$. If nonnegative, its negative part has that bound, and $\bar g_\xi\le C/N_1$ gives the same bound for the positive part. Either contradicts the hit count.

Thus both columns are selected at $N_1$. Their combined mass is $O(R^2\sqrt{N_1}/f)=o(N_1/(R^2 f))$. Retain all rows and only the reference column. Then $M_p=0$, the column gains are unchanged, and the retained gains are bounded by $d_0=C(\delta+a_*)$. Since $N_1d_0=o(1/R)$, \eqref{eq:face-criterion} gives a contradiction.

\subsection{Negative Bias and Truncated Conditional Log Odds}

It remains to consider $A_0<-a_*$. By \eqref{eq:depth} and \eqref{eq:hits} at $U$, both nonreference column probabilities in $z^*$ are $O(\delta)$. Since $\delta=o(a_*)$, the equilibrium gain of $\xi$ relative to its reference is at most $-a_*/2$. Both references are optimal at $z^*$, and their two payoffs sum to zero. Thus $z^{*\top}Fz=-z^\top Fz^*\ge (a_*/2)\xi$ for every $z$. The fixed comparator estimate gives
\begin{equation}\label{eq:xi-mass}
 M:=\sum_{t\le U}\xi_t\le C/a_*=CR^9\Lambda^3 .
\end{equation}

\paragraph{Conditional probabilities.}
Let $\ell_t=\eta\sum_{l=1}^{t-1}g_x(\bx_l)$ and $X'_t=\sigma(\ell_{t+1})$ for $0\le t\le U$. Thus $X'_t$ is the anchor probability at $t+1$ conditional on avoiding $\xi$, and $|\ell_t|\le CR$ through $U+1$. Put $e_t=|x_t/(1-\xi_t)-X'_t|$. We have
\begin{equation}\label{eq:conditional}
 |x_t-X'_t|\le\xi_t+e_t,\qquad
 \sum_{t=1}^U(e_t^2+|X'_t-X'_{t-1}|^2)\le C,\qquad
 \sum_{t=1}^{U-1}|\xi_{t+1}-\xi_t|\le C\sqrt{M+1}.
\end{equation}
Indeed conditioning is Lipschitz because the reference floor bounds its denominator away from zero. Pinsker bounds $e_t^2$ by $Cb_{t+1}$. Inserting the conditional play between the two anchors bounds the squared increment by $C(a_t+b_{t+1})$. For the last estimate insert the anchor at $t+1$ between successive plays. The inequality $\sum_i(\sqrt{p_i}-\sqrt{q_i})^2\le\KL(p\|q)$ follows by applying $-\log v\ge1-v$ to square-root ratios. Hence $\sum_{t=1}^{U-1}(\sqrt{\xi_{t+1}}-\sqrt{\xi_t})^2\le C$. Cauchy--Schwarz against the sums of square roots proves the claim.

\paragraph{The two slopes have opposite signs.}
For $N=U$ or $N=N_2$ take means over that prefix. Each column hits on at least $cN/R$ rounds, one on at least $cN$, and $\bar v_i\le C/N$. Since $M=o(N/R^2)$, Markov's inequality gives $|d_i(\xi_t-\bar\xi)|\le1/(16R)$ outside $o(N/R)$ rounds. Thus on at least half the hits of either column, $c_i(x_t-\bar x)\ge1/(8R)$. This implies $|c_i|\gtrsim1/R$ for both and $\overline{|x-\bar x|}\gtrsim1/R$ from the more frequent one.

For either sign $s=\pm1$, the negative part of $s(x-\bar x)$ has mean half the absolute deviation. Since $|x-\bar x|\le1$, some fixed $\rho>0$ gives at least $c'N/R$ indices with $s(x_t-\bar x)\le-2\rho/R$. If both slopes have sign $s$, then both column gains there are at most $C/N+4(\xi_t+\bar\xi)$. By \eqref{eq:xi-mass} and $\sum_{t\le N}\norm{y_t}_1\le CR^3\sqrt N$, we have $\xi_t+\norm{y_t}_1\le1/(100R)$ outside $o(N/R)$ indices. On the remaining indices both row gains are at most $C\delta+4/(100R)$ by \eqref{eq:bias}. Removing $O(R^2)$ further rounds ensures that the absolute weighted term in \eqref{eq:hit-gap} is below $1/(4R)$. At any surviving index the gap is less than $1/R$, a contradiction.

\paragraph{Improving the bound on $H$.}
Use $N=U$. Assume $H\ne0$ and put $s=\operatorname{sign}(H)$. Define
\[
 I=\{1\le t\le U:s(X'_t-\bar x)\le-\rho/R\},\qquad
 \theta_t=(1-R^2\xi_t/\kappa)_+
\]
for a sufficiently small fixed $\kappa>0$. Passing from $x_t$ to $X'_t$ loses at most $O(RM+R^2)$ of the preceding deviation indices by \eqref{eq:conditional}. Also at most $O(R^2M)$ indices have $\theta_t<1/2$. Hence $\sum_{t\in I}\theta_t\gtrsim U/R$.

For the column $i$ with $sc_i>0$, on $I$ with $\theta_t>0$,
\[
 v_{i,t}\le C/U-|c_i|\rho/R+8(\xi_t+e_t+\bar\xi).
\]
Here $|c_i|\gtrsim1/R$, $\xi_t<\kappa/R^2$ and $\bar\xi=o(R^{-2})$. Choosing $\kappa$ small gives $v_{i,t}\le-|c_i|\rho/(2R)$ except when $e_t\ge c|c_i|/R$. The latter set has size $O(R^2/|c_i|^2)$ by \eqref{eq:conditional}. On its complement the sum of $y_{t,i}$ over these weighted indices is at most $CR^2/|c_i|^2$ by \eqref{eq:weighted}. Since $y_{t,i}\le1$ also on the exceptional set,
\[
 |c_i|\sum_{t\in I}\theta_t y_{t,i}\le CR^2/|c_i|\le CR^3.
\]

Membership in $I$ is equivalent to $s\ell_{t+1}\le k$ for $k=s\log(\tau/(1-\tau))$ with $\tau=\bar x-s\rho/R$. The two deviation counts ensure $\tau\in(0,1)$. Let $\phi(v)=\min(v,k)-\min(0,k)$. A supergradient of this concave function at the \emph{end} of the increment is $\mathbf1_{\{s\ell_{t+1}\le k\}}$, choosing one at equality. Thus
\[
\begin{aligned}
 \eta\sum_{t\in I}\theta_t s g_x(\bx_t)
 &\le \sum_{t=1}^U\theta_t\big(\phi(s\ell_{t+1})-\phi(s\ell_t)\big)\\
 &=\theta_U\phi(s\ell_{U+1})+\sum_{t=1}^{U-1}(\theta_t-\theta_{t+1})\phi(s\ell_{t+1})\\
 &\le CR(1+R^2\sqrt{M+1}),
\end{aligned}
\]
using $\ell_1=0$, $|\phi(v)|\le|v|$ and \eqref{eq:conditional}. The other column contributes a nonnegative term to $sg_x$, so the left side is at least $\eta(|H|\sum_{t\in I}\theta_t-CR^3)$. Dividing by the weight gives, also when $H=0$,
\begin{equation}\label{eq:truncated}
 |H|\le CR^4\sqrt{M+1}/U\le CR^{-39/2}\Lambda^{-37/2}.
\end{equation}

\subsection{Variation While a Column Is Profitable}

Set $N=N_2$, so $N|H|=o(1/R)$. For either column $i$, let $j$ denote the other column. Put $V_t=b_i+c_i X'_t$ and $\omega_t=\min\{1,(16RV_t-1)_+\}$. Where $\omega_t>0$,
\[
 c_i(X'_t-\bar x)\ge1/(16R)-C/N-4\bar\xi\ge1/(32R).
\]
As $|c_i|\le4$ and the slopes have opposite signs, $b_j+c_j X'_t\le C/N+4\bar\xi-|c_j|/(128R)$. Declare $t$ exceptional if $\xi_t+e_t>\kappa'/R^2$, for small fixed $\kappa'>0$. By \eqref{eq:xi-mass} and \eqref{eq:conditional} there are $O(MR^2+R^4)=o(N/R^2)$ exceptions. Off this set each actual gain differs from its conditional approximation by at most $8\kappa'/R^2$. Hence where $\omega_t>0$ off the set,
\[
 v_{i,t}\ge1/(32R),\qquad v_{j,t}\le-|c_j|/(256R),
\]
using $|c_j|\gtrsim1/R$.

Every positive increment of $\omega$ ends at $\omega_t>0$. On such nonexceptional endpoints, the logit update gives
\[
 |X'_t-X'_{t-1}|\le C(|H|+|c_i|y_{t,i}+|c_j|y_{t,j}).
\]
By \eqref{eq:weighted} the two probability sums on these endpoints are $O(R^2)$ and $O(R^2/|c_j|^2)$. Thus the cost of the increments of $X'$ there is $O(N|H|+R^2+R^2/|c_j|)=O(R^3)$. On exceptional endpoints Cauchy--Schwarz and \eqref{eq:conditional} give cost $O(R\sqrt M+R^2)$. The cutoff is $16R$-Lipschitz in $V_t$, and downward variation differs from upward variation by at most one. Therefore
\[
 \sum_{t=1}^{N-1}|\omega_{t+1}-\omega_t|\le C(R^4+R^2\sqrt M).
\]
Every nonexceptional hit of $i$ has $\omega_t=1$. Negative weighted gains can occur only on exceptional rounds, whose total cost is $o(N/R^2)=o(Nf/R)$ since $f\gtrsim1/R$. Denote by $D_i(N)$ and $s_i(t)$ the depth and score for this column. Summation by parts now yields
\[
 \frac{N f}{R}\lesssim \sum_{t=1}^N\omega_t v_{i,t}
 =\omega_N s_i(N)+\sum_{t=1}^{N-1}(\omega_t-\omega_{t+1})s_i(t)
 \le C D_i(N)(R^4+R^2\sqrt M).
\]
Consequently \eqref{eq:depth} bounds the mass of each column by
\[
 \sum_{t\le N}y_{t,i}\le C(R^5+R^3\sqrt M)/f\le C R^{15/2}\Lambda^{3/2}/f .
\]
Retain $x$ and both references, so $d_0=|H|$. By \eqref{eq:xi-mass} the augmented product of excluded masses is
\[
 (1+M_p)(1+M_q)\le CR^{33/2}\Lambda^{9/2}/f
 =o(N/(R^2 f)).
\]
Redistribution changes the first selected column gain only by $d_i\xi_t$, with squared sum at most $16M=o(N/(R^2 f))$. Thus \eqref{eq:face-criterion} gives the final contradiction, proving \Cref{thm:three-upper}. \hfill$\square$

\paragraph{Origin of the exponent.}
Ignoring the slack factors $\Lambda$, the small-bias comparison requires $\sqrt{N_1}$ to dominate $R^4$. The bias threshold is then of order $1/(RN_1)$, leaving a mass budget of order $R^9$ in the other case. The cutoff gives a column mass bound of order $R^{15/2}/f$, so the product comparison leads to the power $2+9+15/2=37/2$ for $N_2$. Finally \eqref{eq:truncated} requires $U$ to dominate $N_2 R^5 R^{9/2}$, giving $28$. The factors in \eqref{eq:prefixes} ensure the strict little-$o$ estimates however slowly $T/R^{28}$ diverges.

\end{document}